\documentclass[11pt,letterpaper]{article}
\usepackage[margin=1in]{geometry}
\usepackage[T1]{fontenc}
\usepackage{lmodern}
\usepackage{amsmath,amssymb,amsthm,mathtools}
\usepackage[expansion=false]{microtype}
\usepackage{graphicx,xcolor}
\usepackage{enumitem}
\usepackage{algorithm}
\usepackage[font=small,labelfont=bf]{caption}
\usepackage[hyperfootnotes=false]{hyperref}
\usepackage{bookmark}
\definecolor{navy}{RGB}{20,57,119}
\hypersetup{
  colorlinks=true,linkcolor=navy,citecolor=navy,urlcolor=navy,
  bookmarksnumbered=true,bookmarksopen=true,bookmarksopenlevel=1,bookmarksdepth=3,
  pdfauthor={Hao Feng, Xiyu Jin, Chenglin Fan, Zhize Li, Junyu Huang, Qilong Feng},
  pdftitle={Minimum Sum of Radii with Outliers: A Deterministic PTAS in n\string^\string{O(log(1/epsilon))\string} Time},
  pdfsubject={Approximation schemes in general metrics},
  pdfkeywords={minimum sum of radii, minimum sum of diameters, clustering with outliers, deterministic approximation schemes}
}
\newtheorem{theorem}{Theorem}[section]
\newtheorem{lemma}[theorem]{Lemma}
\newtheorem{proposition}[theorem]{Proposition}
\newtheorem{corollary}[theorem]{Corollary}
\DeclareMathOperator{\OPT}{OPT}
\DeclareMathOperator{\cost}{cost}
\DeclareMathOperator{\miss}{miss}
\DeclareMathOperator{\diam}{diam}
\DeclareMathOperator{\poly}{poly}
\title{Minimum Sum of Radii with Outliers: A Deterministic PTAS in $n^{O(\log(1/\varepsilon))}$ Time}
\author{%
  Hao Feng\thanks{School of Computer Science and Engineering, Central South University,
    Changsha, Hunan, China.}\hspace{1.42em}
  Xiyu Jin\footnotemark[1]\hspace{1.42em}
  Chenglin Fan\thanks{Department of Computer Science and Engineering,
    Seoul National University, Seoul, South Korea.}\hspace{1.42em}
  Zhize Li\thanks{School of Computing and Information Systems,
    Singapore Management University, Singapore.}\hspace{1.42em}
  Junyu Huang\footnotemark[1]\hspace{1.42em}
  Qilong Feng\footnotemark[1]}
\date{}

\makeatletter
\renewcommand{\@maketitle}{%
  \vspace*{1.6em}\begingroup\centering
  {\LARGE\resizebox{.998\linewidth}{!}{\@title}\vphantom{\@title}\par}
  \vskip 1.4em
  {\large\lineskip .5em\begin{tabular}[t]{@{}c@{}}\@author\end{tabular}\par}
  \endgroup
  \vskip 1.75em}
\makeatother

\begin{document}
\maketitle
\begingroup
\makeatletter
\renewcommand{\@makefntext}[1]{\noindent#1}
\makeatother
\renewcommand{\thefootnote}{}
\footnotetext{Correspondence to Hao Feng (\texttt{fenghao1013@csu.edu.cn})
and Qilong Feng (\texttt{csufeng@mail.csu.edu.cn}).}
\endgroup

\begin{abstract}
In the minimum sum of radii (MSR) problem with outliers, we seek at most $k$ balls
covering at least $n-m$ points of an $n$-point metric space. The objective is to
minimize the sum of the ball radii. We give a deterministic polynomial-time
approximation scheme (PTAS) for MSR with outliers in general metrics that runs in
$n^{O(\min\{k,\log(1/\varepsilon)\})}$ time, improving upon the previous
approximation ratio of $3+\varepsilon$.

A recent randomized PTAS for MSR without outliers runs in $n^{2^{O(1/\varepsilon)}}$ time.
Under the deterministic $k$-Orthogonal Vectors Hypothesis, the logarithmic
dependence of our exponent on $1/\varepsilon$ is asymptotically optimal
for deterministic algorithms in the worst case over~$k$.

Our dynamic program pays for a ball only once, even if several regions share it.
Each subproblem tracks both budgets and $O(\log(1/\varepsilon))$ shared balls.
By fixing the pivots before choosing their radii, we can use short walks on an
expander to enumerate a small family of candidate partitions. We also give a deterministic
polynomial-time $2$-approximation for minimum sum of diameters (MSD) with outliers.
This factor is optimal unless $\mathrm{NP}=\mathrm{RP}$.
\end{abstract}

\section{Introduction}\label{sec1}

In the \emph{minimum sum of radii} (MSR) problem with outliers, we are given an $n$-point
metric space $(V,d)$ and two integers $k$ and $m$. The goal is to cover at least $n-m$
points with at most $k$ balls centered in $V$ while minimizing the sum of their radii.

The optimal cost can be highly sensitive to the outlier budget. Consider five points
at positions $0,1,100,101,$ and $300$ on the real line, with $k=2$. Without outliers,
an optimal solution uses a ball of radius $100$ centered at $1$ and a ball of radius zero
centered at $300$. With just one outlier, we can leave $300$ uncovered and cover the remaining
points with two unit balls, reducing the optimal cost from $100$ to $2$.

For MSR with outliers, Buchem et al.~\cite{BERW24} gave a polynomial-time
$(3+\varepsilon)$-approximation in general metrics. For classical~MSR, Grandoni, Gupta,
and Yadav~\cite{GGY26a} recently resolved a long-standing open problem by giving a
polynomial-time approximation scheme (PTAS).

A natural way to extend their PTAS to MSR with outliers is to guess which points an
optimal solution leaves uncovered and apply the algorithm to the remaining points.
In the example above, we can simply try each of the five points in turn as the outlier.
This approach yields a PTAS for every fixed~$m$, but enumerating all possibilities
introduces a factor of $n^{O(m)}$ in the running time. Alternatively, we can enumerate
the centers and radii of at most $k$ balls. For a fixed center, the set of covered
points changes only at distances to input points, giving at most $n^2$ candidate
balls in total. By counting the points covered by each collection, we can solve MSR
exactly for all outlier budgets in $n^{O(k)}$ time.

However, the exponent of $n$ depends on $m$ in the first approach and on $k$ in the
second. For small~$k$, we can solve the problem exactly by enumeration. For larger~$k$,
we would like to understand how much we can reduce the exponent by allowing a small
loss in accuracy. This motivates the following questions.

\begin{quote}
\itshape
Does MSR with outliers admit a PTAS in general metrics? If so, how small can the
exponent of $n$ be as a function of $k$ and $1/\varepsilon$?
\end{quote}

\begingroup
\setlength{\abovedisplayskip}{5pt plus 1pt minus 2pt}
\setlength{\belowdisplayskip}{5pt plus 1pt minus 2pt}
\setlength{\abovedisplayshortskip}{1pt plus 1pt}
\setlength{\belowdisplayshortskip}{4pt plus 1pt minus 2pt}
\subsection{Our Results}\label{sec11}

Our deterministic PTAS for MSR with outliers runs in $n^{O(\log(1/\varepsilon))}$
time for all $k$ and $m$. Theorem~\ref{thm12} gives matching conditional lower
bounds in the worst case over $k$, even for classical MSR.

\begin{theorem}\label{thm11}
For every $0<\varepsilon\le1/2$, there is a deterministic algorithm for MSR with
outliers in general metrics that returns a family of at most $k$ balls covering at
least $n-m$ points with total radius at most $(1+\varepsilon)$ times the optimum.
The running time is
\[
  n^{O(\min\{k,\log(1/\varepsilon)\})}.
\]
\end{theorem}

For MSR with outliers we improve the ratio from $3+\varepsilon$~\cite{BERW24} to
$1+\varepsilon$. For classical MSR we reduce the running time of a PTAS from
$n^{2^{O(1/\varepsilon)}}$~\cite{GGY26a} to $n^{O(\log(1/\varepsilon))}$.
\linespread{0.97}\selectfont
Appendix~\ref{appE} makes the exponent explicit up to an additive constant,
at the cost of increasing the base from $n$ to $n/\varepsilon$.
By rounding the radii of shared balls, both the randomized
(Theorem~\ref{thmE1}) and deterministic (Corollary~\ref{corE2}) algorithms run in time
\[
  \left(\frac{n}{\varepsilon}\right)^{\min\{k,\log(1/\varepsilon)\}+O(1)}.
\]

\begin{theorem}\label{thm12}
Fix an outlier budget $m\ge0$ and a computable function $f$.
Under the deterministic $k$-Orthogonal Vectors Hypothesis, no deterministic
algorithm achieves a $(1+\varepsilon)$-approximation for MSR in time
\[
  f(k,\varepsilon)n^{o(\min\{k,\log(1/\varepsilon)\})},
\]
where the little-$o$ bound holds uniformly in $k$ and $\varepsilon$ as
$\min\{k,\log(1/\varepsilon)\}\to\infty$.
Under the randomized hypothesis, the bound extends to randomized algorithms
that succeed with probability at least~$7/8$.
\end{theorem}

Both bounds persist on metrics arbitrarily close to tree metrics
(Corollary~\ref{cor44}). For general metrics, fix $k\ge4$, $m\ge0$, and a
rational $0<\varepsilon<1/(2^k-1)$. If each distance uses $O(\log n)$ bits,
the optimal exponent of $n$ in the total running time is exactly $k$ for each
algorithm class under the corresponding hypothesis (Theorem~\ref{thmD1}).

We extend our deterministic algorithm to the \emph{minimum sum of diameters}
(MSD) problem with outliers. The goal is to partition at least $n-m$ points
into at most $k$ clusters while minimizing the sum of their diameters.

A cluster of diameter $D$ fits in a ball of radius $D$, and a ball of radius $r$
has diameter at most $2r$. Thus, applying Theorem~\ref{thm11} with accuracy parameter
$\varepsilon/2$ gives a $(2+\varepsilon)$-approximation.
To achieve a factor of $2$, it suffices to find a feasible ball cover whose total
radius is at most the optimal sum of diameters. We obtain such a cover by
keeping shared balls at their original radii and reusing subproblems across scales.

\begin{theorem}\label{thm13}
There is a deterministic polynomial-time algorithm for MSD with outliers in general
metrics that partitions at least $n-m$ points into at most $k$ clusters of total
diameter at most twice the optimum.
\end{theorem}

Using the reduction of Doddi et al.~\cite{DMR00}, we show that this factor is optimal
unless $\mathrm{NP}=\mathrm{RP}$, even when $m=0$ (Appendix~\ref{appC}).
For fixed $k$, the algorithms of Theorems~\ref{thm11} and~\ref{thm13} each handle all
outlier budgets in a single run within their stated time bounds (Corollary~\ref{cor57}).

\par\endgroup
\subsection{Technical Overview}\label{sec12}

A single ball may cover points in several regions of a recursive partition.
How many such balls must a subproblem remember? We show that each subproblem
needs to track only $O(\log(1/\varepsilon))$ shared balls for MSR and a constant
number for MSD.

\subsubsection{A PTAS for MSR with Outliers}

While there may be exponentially many ways to choose $m$ outliers from $V$, there
are only $m+1$ ways to distribute the outlier budget between two regions. If the
partition splits no ball of an optimal cover, we can solve the two regions
independently once we also decide how many balls each may use. This suggests a
dynamic program that tries all allocations of the two budgets.

When a partition splits a ball $B$ of the optimal cover, paying for it in both
regions could increase the total cost and exceed the limit of $k$ balls.
We therefore let the two regions
\emph{share} $B$. We pay for it once, at its first split, and pass its center
and original radius to every subregion it intersects.

For each set of inherited balls, the dynamic program stores a table of minimum
additional costs indexed by the number of new balls and the number of points
reported as uncovered. Each table has polynomial size. The number of tables
depends on how many balls the region inherits. With at most $n^2$ choices of
center and radius per ball, tracking up to $h$ balls takes $n^{O(h)}$ tables.

Tracking previously opened balls also plays a central role in the PTAS of Grandoni,
Gupta, and Yadav~\cite{GGY26a}. Their dynamic program for the Lagrangian relaxation
of MSR tracks up to $2^{O(1/\varepsilon)}$ such balls per state. We keep both budgets
explicit and obtain a logarithmic bound on $h$ by controlling how shared balls
accumulate across scales.

To see how we limit this number, fix an optimal cover and follow its balls through
the recursion. When a ball of radius $r$ is first split, we enlarge it once to
radius $(1+\varepsilon/2)r$. If a descendant region meets the original ball and
has diameter at most $\varepsilon r/2$, the enlarged ball covers the entire region
by the triangle inequality (Figure~\ref{figsharing}). We can stop there.

Each region of scale $D$ lies in a ball of radius $D$ and hence has diameter at
most $2D$. In a region that still requires subdivision, every shared ball thus has
original radius less than $4D/\varepsilon$. Call a shared ball \emph{large} if its
original radius exceeds $D$ and \emph{small} otherwise. Group the large balls by
radius into intervals $[s,2s)$ for $s=D,2D,4D,\ldots$. Since each ball meets the
region, its center lies within $D+2s$ of the center of the enclosing ball. A
single ball of radius $D+4s\le 5s$ at that center covers the entire group. Six
balls would cost at least $6s$, contradicting optimality. Thus each of the
$O(\log(1/\varepsilon))$ intervals contributes at most five balls.

\paragraph{Controlling small balls across scales.}
Arbitrarily many small balls can have total radius less than $D$. We first bound
the number of new shared balls per scale along a recursive path. \looseness=-1 An optimal ball
remains \emph{pending} until it is first split or the region containing it terminates. The pending balls
lie entirely inside their region. If their radii sum to at least $D$, the enclosing
ball can replace them at no extra cost. We thus need only consider subdivisions
where the pending radii sum to less than $D$.

We describe the sampling variant first. Among the unassigned points, we choose a
pivot with the most unassigned points within distance $D/64$. We then form a subregion
from the unassigned points within a random radius of the pivot. The pivot \emph{reaches} a pending ball if it takes at least
one of its points. Our idea is to bound the number of balls split by each pivot
in proportion to the total radius of the balls it reaches for the first time.
Let $W_i$ denote this total radius for pivot $i$, and let $t_i$ be the number
of these balls it splits. We seek radii satisfying $t_i\le\kappa W_i/D$ for a
fixed integer $\kappa$. Each ball reached is
either split or passed intact to a subregion of scale $D/2$. Only the points left
over can stay at scale $D$. Thus each ball contributes to at most one $W_i$ at
this scale. Since $\sum_i W_i<D$, at most $K=\kappa-1$ balls become shared.

Even one new ball per scale could leave a region with many small shared balls.
Suppose two such balls $A$ and $B$ meet a region of scale $D'$. Their radii are
at most $D'$, so
\[
  d(c_A,c_B)+r_B\le r_A+2D'+2r_B\le r_A+4D'.
\]
Suppose $A$ was already shared when $B$ was first split at scale $D$. If $D$
was much larger than $D'$, increasing the radius of $A$ by just a small fraction
of $D$ would have sufficed to cover $B$.

At the start of a subdivision at scale $D$, an inherited small ball $A$
\emph{protects} a pending ball $B$ if $d(c_A,c_B)+r_B\le r_A+\alpha D$ for a
small constant $\alpha>0$. We call a pending ball \emph{forbidden} if at least
$K$ inherited small balls protect it. For the sampling variant we require
that no forbidden ball be split.

Return to the small shared balls in our region of scale $D'$. Consider the
last scale $D\ge 4D'/\alpha$ at which one of these balls was first split, if
such a scale exists. Let $B$ be a ball first split at this scale. Every ball
from an earlier scale protected $B$ at that split, since $4D'\le\alpha D$.
All earlier scales together thus contribute fewer than $K$ balls. Scale $D$
itself contributes at most $K$, as does each of the $O(\log(1/\alpha))$ scales
in $[D',4D'/\alpha)$. This gives a constant bound.

\paragraph{Sampling the partitions.}
We sample partitions without knowing the optimal cover and let the dynamic
program choose among them. We first bound the total radius of the forbidden
balls. This limits the number of candidate radii that can split at least one
of them.
Increasing the radius of $A$ by $\alpha D$ would
cover all pending balls it protects. By optimality, their radii sum to at most
$\alpha D$. Summing over the $h$ inherited small balls counts each forbidden
ball at least $K$ times, bounding their total radius by $h\alpha D/K$. A ball
of radius $r$ can be split only over an interval of length at most $2r$.
Using $h=O(K\log(1/\alpha))$, we show that a constant fraction of candidate
radii split no forbidden ball and satisfy $t_i\le\kappa W_i/D$.

One pivot suffices in dense regions. In sparse regions, multiplying constant
success probabilities over many pivots could give an exponentially small bound.
At each pivot we scan radii in increasing order, accepting each independently
with probability $p$ until the first success. An auxiliary process that skips
unsuitable radii finishes with constant probability. To match a completed
sequence with $F$ skips, the sampler must reject all $F$ skipped radii.

Each skipped radius would split a pending ball reached by the accepted radius.
No later pivot can charge that ball. Since the pending radii sum to less than $D$,
the splitting intervals have total length less than $2D$. At most $n$ intervals
and grid spacing $\Theta(D/n)$ give $F=O(n)$. For our choice $p=O((\log n)/n)$,
the probability cost $(1-p)^F$ is therefore at least inverse polynomial in $n$.

If the optimum is positive, we guess the largest optimal radius $r_{\max}$ and join
points at distance at most $2r_{\max}$. Each optimal ball lies in a single
component of diameter at most $2nr_{\max}$. We start at this scale and stop
at or below $u\le\varepsilon r_{\max}/(2k)$.

With independent attempts at each region and independent child copies, a component
succeeds with probability at least $1/2$ for the correct guess. Taking
$\lceil\log(n/\delta)\rceil$ independent copies per component gives simultaneous
success with probability at least $1-\delta$ for $0<\delta<1/2$. A potential based
on local densities bounds the total number of copies and attempts per guess by
$(n/\varepsilon)^{O(1)}\log(n/\delta)$.

\paragraph{Generating partitions deterministically.}
A sampled radius can change which pivot comes next. To fix a whole batch
of pivots in advance, we apply the same density rule to an auxiliary set.
After each pivot we delete only points within distance $D/64$, which every
candidate radius covers. The same potential applies to the children's auxiliary sets.

At each pivot we charge splits of light balls (radius below $D/22$) to balls
reached at a common lower bound on the radius. Several separated groups of
radii can share this charge. For the argument across scales it suffices to
count protectors of radius at most $D/4096$. \enlargethispage*{6pt}
\looseness=-1 {\spaceskip=3.2pt plus 1.5pt minus 1.3pt
The groups are so far apart that, for each such protector, at most one
group contains a radius that cuts a ball it protects.} A counting argument
then lets us select a group affected by fewer than $K$ protectors without
changing the charge.

We encode radii by symbols so that the allowed symbol sets have a Cartesian
product of inverse polynomial relative size. For each pivot, consider the
short walks on an expander whose endpoints give allowed symbols. From a
suitable starting seed, the product of these sets of walks still has inverse
polynomial relative size. A small hitting set therefore supplies a choice
for every pivot at once, without knowing which symbols are allowed. We try
every seed at each component root. From a suitable seed, the same list of walk
endpoints contains a suitable seed for each child.
Section~\ref{secDet} bounds the cost of both uses.

\paragraph{Approximation guarantee.}
Fix $n-m$ target points covered by the optimal solution. Enlarging shared balls
once adds at most $(\varepsilon/2)\OPT_m$. The second loss comes from stopping
early. If a target point still needs coverage at scale $u$ or below, a single
ball of radius at most $u$ replaces at least one pending ball in its region.
Thus we cover all target points with at most $k$ balls and pay at most
$ku\le(\varepsilon/2)\OPT_m$ extra for stopping early.
With $O(\log(1/\varepsilon))$ shared balls per subproblem,
combining the tables takes $n^{O(\log(1/\varepsilon))}$ time. Together with
exact enumeration for small $k$, this proves Theorem~\ref{thm11}.

\subsubsection{A Matching Running Time Lower Bound}

We first reduce $k$-Orthogonal Vectors ($k$-OV) to MSR with $k$ balls and no
outliers. For an integer $R\ge1$, set $w_i=R2^{i-1}$ and $S=R(2^k-1)$.
At $R=1$, $S$ and $S+1$ are the thresholds in Gadekar's reduction~\cite{Gad26},
which gives cost at most $2^k-1$ on yes-instances and at least $2^k$ on
no-instances. We adapt his auxiliary points and geometrically increasing radii to
force any cover of cost below $S+1$ to choose exactly one vector from each
list $i$ as a center with radius in $[w_i,w_i+1)$. The distance from vector
$v$ in list $i$ to coordinate $j$ is $w_i+v[j]$. Thus each ball covers
precisely the coordinates where its vector is zero. Together the balls cover
all coordinates exactly when the selected vectors form an orthogonal tuple.

Increasing one radius to $w_i+1$ covers all coordinates. Thus the optimum
is exactly $S$ on yes-instances and $S+1$ on no-instances. For
$\varepsilon=1/(R2^k)$ we have $\varepsilon S<1$, so a
$(1+\varepsilon)$-approximation distinguishes the cases. Since
$\log(1/\varepsilon)=k+\log R$, a uniform exponent of
$o(\min\{k,\log(1/\varepsilon)\})$ would give an $o(k)$ exponent for $k$-OV.
The deterministic reduction and verification give both bounds in
Theorem~\ref{thm12} under their respective hypotheses. Adding $m$ isolated
points preserves the gap for outlier budget $m$. Below cost $S+1$, covering $t$ isolated
points requires $t$ separate balls that can instead cover the at most $t$
omitted original points at radius zero. Increasing $R$ preserves the
gap of one while allowing us to supply a depth-two tree with leaf metric
$d\le d_T\le(1+1/R)d$.

\subsubsection{A 2-Approximation for MSD with Outliers}

To obtain a factor of $2$ for MSD, we eliminate both sources of loss in the MSR
algorithm. We keep shared balls at their original radii and remove the stopping
scale.

Represent each optimal cluster by a ball centered at one endpoint of a diametral
pair, with radius equal to the cluster diameter. A partition can split this ball
even when all members of the cluster lie on the same side. In that case we can
leave the entire cluster to that side. We let each subregion choose a subset of
the shared balls, so the analysis can pass a ball only to regions containing
members of its cluster. At most three clusters of diameter greater than $D$ can
meet a region of scale $D$. Merging four would give a cluster of diameter at
most the sum of the two largest diameters plus $2D$, strictly less than the sum
of all four. A similar protection argument for small clusters then gives a
constant bound without enlarging any ball.

Without a stopping scale, a region may keep all its points through many
halvings. We group the scales into segments of $O(\log n)$ halvings.
At each scale $D$ we shift the grid of partition radii slightly so
that no pivot separates points within distance $D/n^{O(1)}$ of each
other. For a fixed starting center and scale we generate the partitions
of a segment on the entire starting ball. Each part at the end is so
small that every pivot test made before the segment is constant on it.
Consequently, restricting the input to the points that actually arrived
either keeps the entire part or eliminates it. There are only polynomially many possible
starting centers and scales, and each pair yields only polynomially many
boundary parts. We therefore compute the tables for each distinct segment
entrance once, trying all root seeds, and reuse them whenever that entrance recurs. The resulting cover
costs at most the optimal sum of diameters, giving the desired factor of $2$.

\subsection{Related Work}\label{sec13}

Charikar and Panigrahy~\cite{CP01} gave the first polynomial-time constant-factor
approximation for classical MSR. Their primal-dual algorithm achieves a ratio of
$3.504+\varepsilon$, which Friggstad and Jamshidian~\cite{FJ22} later improved to
$3.389$. For MSR with outliers, Ahmadian and Swamy~\cite{AS16} obtained the first
constant-factor approximation, achieving a ratio of $12.365$. Buchem, Ettmayr, Rosado, and Wiese~\cite{BERW24} subsequently
improved both ratios to $3+\varepsilon$.

\begingroup\frenchspacing\looseness=-1
A parallel line of work studied the time needed to achieve a $(1+\varepsilon)$-approximation.
\mbox{Gibson} et~al.~\cite{GKK10} used recursive partitions to obtain a quasi-polynomial-time
approximation scheme for classical MSR. In metrics of bounded doubling dimension,
Banerjee et~al.~\cite{BBGH24} developed hierarchical partitions that yield PTASs for
both MSR and MSD. For classical MSR in general metrics, Grandoni, Gupta, and Yadav~\cite{GGY26b}
first gave a deterministic approximation scheme running in
$f(k,\varepsilon)n^{\poly(1/\varepsilon)}$ time.
In a subsequent breakthrough, they obtained a randomized PTAS~\cite{GGY26a}.\par\endgroup

Gadekar~\cite{Gad26} used a gap of $2^k-1$ versus $2^k$ to rule out
$f(k,\varepsilon)n^{o(k)}$-time approximation schemes for classical MSR under
the Exponential Time Hypothesis (ETH). Subexponential-time algorithms for
$3$-SAT have since refuted ETH~\cite{Cla26,Ope26}. We base our deterministic
and randomized lower bounds directly on the corresponding $k$-OV hypotheses.
Both bounds hold even on metrics arbitrarily close to trees. For fixed
parameters, the optimal exponent is $k$ under the conditions of
Section~\ref{sec11} (Theorem~\ref{thmD1}).

For MSD without outliers in general metrics, Banerjee et~al.~\cite[Theorem~3]{BBGH25}
gave an exact $n^{O(k)}$-time algorithm, and Grandoni, Gupta, and Yadav~\cite{GGY26b}
obtained an FPT approximation scheme. In polynomial time, Eube and R\"oglin~\cite{ER26}
achieved a ratio of $4+\varepsilon$, which Grandoni, Gupta, and Yadav~\cite{GGY26a}
improved to $2+\varepsilon$ via the standard reduction from MSD to MSR. For MSD with
outliers, Buchem et~al.~\cite{BERW24} used the same reduction to obtain
a~\mbox{$(6+\varepsilon)$-approximation}.

\section{Preliminaries}\label{sec2}

Let $(V,d)$ be an $n$-point metric space, and let $1\le k\le n$ and $0\le m\le n$ be
integers. For $c\in V$ and $r\ge 0$, write $B(c,r)=\{v\in V:d(c,v)\le r\}$. We identify
each ball $B$ by its center $c_B$ and radius $r_B$. For a family $\mathcal F$ of balls,
we define its cost and the number of points it leaves uncovered by
\[
 \cost(\mathcal F)=\sum_{B\in\mathcal F} r_B,\qquad
 \miss(\mathcal F)=\left|V\setminus\bigcup_{B\in\mathcal F} B\right|.
\]
A family $\mathcal F$ is feasible for MSR if $|\mathcal F|\le k$ and $\miss(\mathcal F)\le m$.
Let $\OPT_m$ denote the minimum cost of a feasible family.

For MSD, the diameter of a nonempty cluster $C\subseteq V$ is
$\diam(C)=\max_{u,v\in C}d(u,v)$. We write $\OPT_m^{\mathrm{diam}}$ for the minimum
sum of diameters of at most $k$ disjoint nonempty clusters covering at least $n-m$ points.

We write $\log$ for $\log_2$ and measure time in bit operations. The input specifies the full
distance matrix and all numerical parameters as binary-encoded rationals. For MSR, we suppress
fixed-degree polynomial factors in the input length unless we report the \emph{total running time}.

Since a ball of radius zero covers only its center, $\OPT_m=0$ if and only if $n-m\le k$.
Henceforth, assume $n-m>k$. Let $\mathcal F^\star$ be an optimal MSR cover with as few
balls as possible, and let $X^\star$ be any set of $n-m$ points it covers.
We fix both before the algorithm makes any random choices. To preserve feasibility, it suffices
to cover $X^\star$ with at most $k$ balls centered anywhere in $V$.

For each $B\in\mathcal F^\star$, some point of $X^\star$ is covered only by $B$.
Otherwise, removing $B$ would give a feasible cover with fewer balls at no greater cost.
Among all such points, choose $v$ maximizing $d(c_B,v)$. Shrinking $B$ to radius $d(c_B,v)$ preserves coverage of $X^\star$, so
optimality implies $r_B=d(c_B,v)$. Thus, every ball in $\mathcal F^\star$ belongs to
the candidate set
\[
 \mathcal B=\{B(c,d(c,v)):c,v\in V\},\qquad |\mathcal B|\le n^2.
\]
In particular, $r_{\max}=\max_{B\in\mathcal F^\star}r_B$ is a positive distance in $V$.

The same optimality argument extends from shrinking a single ball to merging several balls. We
will use the following lemma to bound the total radius of balls in $\mathcal F^\star$ that
intersect a given region.

\begin{lemma}\label{lem21}
Let $\mathcal A$ be a nonempty subfamily of $\mathcal F^\star$. If replacing the balls in
$\mathcal A$ by a single ball of radius $R$ preserves the coverage of $X^\star$, then
\[
 \sum_{B\in\mathcal A}r_B\le R.
\]
The inequality is strict whenever $|\mathcal A|\ge 2$.
\end{lemma}

\begin{proof}
The resulting cover uses at most $|\mathcal F^\star|-|\mathcal A|+1\le k$ balls. By the
optimality of $\mathcal F^\star$, the replacement cannot reduce the total cost. Hence,
$\sum_{B\in\mathcal A}r_B\le R$. If $|\mathcal A|\ge 2$, equality would yield a minimum-cost
cover with fewer balls, contradicting our choice of $\mathcal F^\star$.
\end{proof}

\section{A PTAS for MSR with Outliers}\label{sec3}

For $k\le\log(1/\varepsilon)$, we can solve MSR with outliers exactly in $n^{O(k)}$ time.
By Section~\ref{sec2}, $\mathcal F^\star\subseteq\mathcal B$ and $|\mathcal B|\le n^2$,
so it suffices to enumerate all subfamilies of $\mathcal B$ of size at most $k$.

For larger $k$, we generate recursive partitions of $V$ and combine solutions for the
resulting regions by dynamic programming. A single ball may cover points in several regions.
At each subdivision, we enumerate sets of candidate balls to share among the subregions.
Each shared ball counts only once toward both the cost and the limit of $k$ balls.
We use $\mathcal F^\star$ only in the analysis. By following its balls through the
partitions, we show that tracking $O(\log(1/\varepsilon))$ shared balls per subproblem
suffices for a $(1+\varepsilon)$-approximation.

We give two ways to generate partitions for the same tables. We present sampling first
because the deterministic construction reuses its density rule and potential
function. Section~\ref{secDet} gives the deterministic generator for
Theorem~\ref{thm11}, which we adapt to MSD in Section~\ref{sec5}.

\subsection{Recursive Partitions and Shared Balls}\label{sec31}

The diameter of $V$ can be arbitrarily large compared with the largest optimal radius
$r_{\max}$. To limit the range of scales in the recursion, we first divide $V$ into
components of bounded diameter. By Section~\ref{sec2}, it suffices to try each distinct
positive distance in $V$ as a guess $r$ for $r_{\max}$. For each guess, we join pairs of
points at distance at most $2r$ and process the connected components separately. Each
component has diameter at most $2(n-1)r$, since any two of its points are joined by a path
of at most $n-1$ edges. For $r=r_{\max}$, all points of each ball in $\mathcal F^\star$
are pairwise at distance at most $2r$ and hence lie in a single component.

A region is a triple $(S,z,D)$ with $S\subseteq B(z,D)$. We call $D$ the scale of the
region. For each component $S$, we choose an arbitrary $z\in S$ and start with
$(S,z,2nr)$. Set $\sigma=\varepsilon/2$ and $u=r/\lceil k/\sigma\rceil$. We use
$\sigma$ to enlarge shared balls and $u$ as the stopping scale.

In the sampling variant we first halve the scale as long as we can keep the points together.
While $|S|>1$, $D>u$, and $S\subseteq B(x,D/2)$ for some $x\in S$, we replace $(S,z,D)$
by $(S,x,D/2)$. We stop subdividing if $S$ is a singleton or $D\le u$. Otherwise, no
ball of radius $D/2$ centered in $S$ contains all of $S$.

We form subregions by choosing one or more pivots. The local density of an unassigned
point is the number of unassigned points within distance $D/64$ of it. We choose a pivot
$x$ of maximum local density, sample a radius $R\in[D/64,D/2)$, and assign all remaining
points within distance $R$ of $x$ to a subregion centered at $x$ of scale $D/2$. The
preliminary halvings ensure that each such subregion is a proper subset of $S$.

If the first pivot has local density at least $|S|/8$, we stop after this pivot.
Otherwise, we continue choosing pivots until no points remain or the maximum local
density falls below the threshold in Section~\ref{sec34}. Any remaining points form
a \emph{residual region} with center $z$, which may already belong to another subregion.
Only the residual region retains scale $D$.

The deterministic generator uses the same stopping scale and density thresholds.
It chooses pivots on an auxiliary set before assigning points of the region.
The following sharing and terminal rules apply to both generators.

A subdivision \emph{splits} a ball if it places points of the ball in different subregions.
To see why sharing helps, consider a ball $A\in\mathcal F^\star$. When a subdivision
first splits $A$, we open the enlarged ball $A^+=B(c_A,(1+\sigma)r_A)$ and pay for it
just once. At this and every subsequent
subdivision, a child inherits the center and original radius of $A$ exactly when it
intersects $A$. We use $A^+$ to determine which points in the child are covered.

\begin{figure}[!htb]
  \centering
  \includegraphics[width=.94\linewidth]{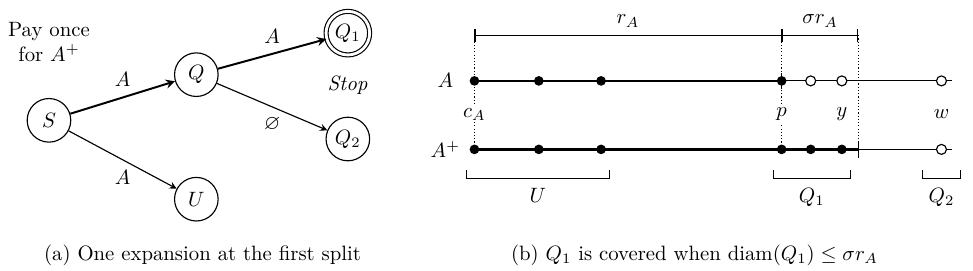}
  \caption{When the partition of $S$ first splits $A$, we pay for $A^+$ just once. The bold arrows trace
  $A$ to $Q_1$. Filled dots indicate points covered by $A$ (top) and $A^+$ (bottom).
  The expansion covers all of $Q_1$, including $y$, but misses $w$ in $Q_2$.
  Distances are schematic.}\label{figsharing}
\end{figure}

A single enlargement limits how far we need to pass $A$ down the recursion. In
Figure~\ref{figsharing}, $Q_1$ inherits $A$ because it contains a point $p\in A$.
For every $y\in Q_1$, the triangle inequality gives
\[
 d(c_A,y)\le d(c_A,p)+d(p,y)\le r_A+\diam(Q_1).
\]
Thus, if $\diam(Q_1)\le\sigma r_A$, the enlarged ball covers all of $Q_1$, and we can
stop there without opening another ball.

If the inherited expansions leave some points of $S$ uncovered, we can still afford to
stop once $D\le u$. At these scales, a single ball $B(z,D)$ covers $S$ at cost at most
$u$. For $r=r_{\max}$, the total cost of up to $k$ such openings is bounded by
$ku\le\sigma r\le\sigma\OPT_m$. This stopping rule also makes the number of scales
independent of the minimum distance between distinct points in $V$.

At any scale, the dynamic program may stop and cover $S$ with one additional ball at
cost $D$, or at zero cost for a singleton. Alternatively, given the inherited set $H$,
it may open no new ball and report $\bigl|S\setminus\bigcup_{A\in H}A^+\bigr|$ points
as uncovered. Summing these counts over the disjoint terminal regions gives an upper
bound on the total number of uncovered points.

\subsection{Dynamic Programming with Outliers}\label{sec32}

For a fixed guess $r$, consider the recursive partitions generated by either
Section~\ref{sec34} or Section~\ref{secDet}. Each occurrence of a region $(S,z,D)$ in the recursion is a \emph{copy}
with its own set of available partitions. At each copy, the dynamic program can either stop
as described in Section~\ref{sec31} or choose a partition and decide which balls to share
among the subregions.

Two choices of the inherited set $H$ may leave equally many points uncovered in $S$, yet the cost
of covering those points can differ. We therefore keep a separate table $T_{S,H}$ for each
inherited set $H$ in each copy. For $0\le a\le k-|H|$ and $0\le t\le |S|$, the entry
$T_{S,H}[a,t]$ is the minimum additional cost over the terminal choices and recursive
transitions available at this copy, with exactly $a$ new openings and exactly $t$ points of $S$
reported as uncovered. Count openings before removing dupli\-cates, including zero radii but
excluding inherited balls. Other balls may cover reported points, so $t$ is an upper bound on
the actual miss count. Unavailable or out-of-range entries have value $+\infty$.

Each table has at most $(k+1)(|S|+1)$ entries, but inherited sets of size $h$ alone may
require $\binom{|\mathcal B|}{h}$ tables. We keep tables for $|H|\le\min\{k,W\}$ and allow
at most $K$ newly shared balls per subdivision, with at most $W$ inherited and newly shared
balls in total. For both generators we take $K=21$ and
$W=294+\lceil\log(8/\varepsilon)\rceil$.
Sections~\ref{sec33}--\ref{secDet} show why these bounds suffice.

We initialize each table $T_{S,H}$ using the two terminal choices described in
Section~\ref{sec31}. Let $t_H=|S\setminus \bigcup_{A\in H} A^+|$ be the number of points in $S$
outside the inherited expansions. If we open no additional ball, we report these $t_H$ points as
uncovered and set $T_{S,H}[0,t_H]=0$. For example, $T_{Q_1,\{A\}}[0,0]=0$ in
Figure~\ref{figsharing}. If $|H|<k$, we can instead cover all of $S$ with one
additional ball, initializing $T_{S,H}[1,0]$ to $D$, or to zero if $S$ is a singleton.

For each available partition $\mathcal P$ of $S$, we enumerate sets of newly shared balls
$\mathcal C\subseteq\mathcal B\setminus H$. Each ball in $\mathcal C$ must have radius at
most $r$, lie entirely in $S$, and be split by $\mathcal P$. We require $|\mathcal C|\le K$
and $|H|+|\mathcal C|\le\min\{k,W\}$. When $|H|=W$, we can still subdivide by taking
$\mathcal C=\emptyset$. Each child $U\in\mathcal P$ inherits the balls
\[
 H_U=\{A\in H\cup\mathcal C:A\cap U\ne\emptyset\}
\]
and can use their expansions at no additional cost.

Once $\mathcal C$ is fixed, we distribute the remaining openings and the outlier budget
among the children. For each $U\in\mathcal P$, we first take the entrywise minimum of
$T_{U,H_U}$ over the copies of $U$ generated for this partition. We merge the resulting tables one at a time, using the following
rule for tables $F$ and $G$.
\begin{equation}\label{eq2}
 (F*G)[a,t]=\min_{\substack{a_1+a_2=a\\ t_1+t_2=t}}
 \bigl(F[a_1,t_1]+G[a_2,t_2]\bigr).
\end{equation}
The merged table $M$ already reflects coverage by inherited expansions, so $t$ is unchanged.
We add the $|\mathcal C|$ openings and their cost once at $S$. For $a+|\mathcal C|+|H|\le k$, we update
\[
 T_{S,H}[a+|\mathcal C|,t]\leftarrow
 \min\{T_{S,H}[a+|\mathcal C|,t], M[a,t]+(1+\sigma)\cost(\mathcal C)\}.
\]

We use the same merging rule to combine the connected components. For each guess $r$,
the root of each component $S$ inherits no balls. We therefore take the entrywise
minimum of $T_{S,\emptyset}$ over its root copies and combine the resulting tables
using~\eqref{eq2}. Taking the entrywise minimum over all guesses gives the global table $T$.
To guarantee feasibility, we also
consider a single ball covering $V$ for $T[1,0]$. We return the solution of minimum cost among
entries with $a\le k$ and $t\le m$. To recover it, we record a minimizing choice for each
finite entry, including the allocation of both budgets in each application of~\eqref{eq2}.

\begin{lemma}\label{lem31}
From any finite entry $T_{S,H}[a,t]$, we can recover a family $\mathcal F$ of at most $a$ balls
of total cost at most $T_{S,H}[a,t]$ and a set $R\subseteq S$ of exactly $t$ reported points
such that
\[
 S\setminus R\subseteq \bigcup_{B\in\mathcal F} B\cup \bigcup_{A\in H} A^+.
\]
In particular, every finite entry $T[a,t]$ yields a family $\mathcal F$ with $|\mathcal F|\le
a$, $\cost(\mathcal F)\le T[a,t]$, and $\miss(\mathcal F)\le t$.
\end{lemma}

\begin{proof}
We induct on the height of the recursion, following the recorded choices. If we terminate
without opening a ball, take $\mathcal F=\emptyset$ and $R=S\setminus \bigcup_{A\in H} A^+$. If
we terminate by covering $S$, take the single ball used at termination and $R=\emptyset$. Both
choices satisfy the claim.

Otherwise, let $\mathcal P$ and $\mathcal C$ be the chosen partition and newly shared
balls. For each $U\in\mathcal P$, take the selected entry $T_{U,H_U}[a_U,t_U]$ in its
minimizing copy. Since we open $|\mathcal C|$ shared balls at $S$, equation~\eqref{eq2} gives
$\sum_U a_U=a-|\mathcal C|$ and $\sum_U t_U=t$.
By induction, we recover $\mathcal F_U$ and $R_U$ for each $U$. Set
\[
 \mathcal F=\{A^+:A\in\mathcal C\}\cup \bigcup_{U\in\mathcal P}\mathcal F_U,
 \qquad R=\bigcup_{U\in\mathcal P} R_U.
\]
The sets $R_U$ are disjoint, so $|R|=t$. Each point in $U\setminus R_U$ is covered by $\mathcal
F_U$ or by the expansion of a ball in $H_U\subseteq H\cup\mathcal C$. This proves the inclusion.
Since we open $A^+$ only once for each $A\in\mathcal C$, we have $|\mathcal F|\le|\mathcal
C|+\sum_U a_U=a$ and
\[
 \cost(\mathcal F)\le(1+\sigma)\cost(\mathcal C)+\sum_{U\in\mathcal P}T_{U,H_U}[a_U,t_U]=T_{S,H}[a,t].
\]
If two openings produce the same ball, we keep just one copy.

Finally, the connected components are disjoint and their roots inherit no balls. For the
selected guess, the same argument gives at most $a$ balls of cost at most $T[a,t]$ covering all
but at most $t$ points of $V$. The single ball considered separately for $T[1,0]$ also satisfies
the claim.
\end{proof}

Lemma~\ref{lem31} guarantees feasibility for either partition generator. To bound the cost,
we now follow the optimal cover $\mathcal F^\star$ for the correct guess $r=r_{\max}$.
The choices below depend on $\mathcal F^\star$ and $X^\star$ and serve only in the analysis.

A ball of $\mathcal F^\star$ remains \emph{pending} until it is first split or the region
containing it terminates. Initially all balls are pending in their respective components. At each
subdivision we share every pending ball that is split and pass each other pending ball
intact to the unique child containing it.

At a region $(S,z,D)$ after any preliminary halvings, let $\mathcal A_S$ be the set of pending
balls and $H$ the set of inherited shared balls. If the inherited expansions cover
$S\cap X^\star$, we stop without opening a ball. Otherwise, we cover $S$ with a single ball
if $S$ is a singleton or if
\[
 D\le u\qquad\text{or}\qquad D\le\sum_{A\in\mathcal A_S}r_A.
\]
The second inequality allows us to replace all pending balls in $S$ by $B(z,D)$ without
increasing their total cost.
If we do not stop, the region \emph{requires subdivision}, regardless of which partitions
are available. We then choose an available partition and a copy of each child
and proceed recursively. A \emph{trace} of $\mathcal F^\star$ consists of these choices
in one root copy of a component and in all selected descendants down to the terminal regions.
A \emph{prefix} records the choices made so far, without assuming that any unfinished
region has a valid continuation.

\begin{lemma}\label{lem32}
For $r=r_{\max}$, suppose that each connected component has a trace of $\mathcal F^\star$ in
which every subdivision with inherited set $H$ and newly split set $\mathcal C$ satisfies
$|\mathcal C|\le K$ and $|H|+|\mathcal C|\le W$. Then the dynamic programming table contains
an entry $T[a,t]$ satisfying
\[
 a\le k,\qquad t\le m,\qquad T[a,t]\le(1+\varepsilon)\OPT_m.
\]
\end{lemma}

\begin{proof}
Fix such a trace in each connected component. Every point of $S\cap X^\star$ outside the
inherited expansions belongs to a pending ball in $S$. Indeed, if a ball covering this point had
been split earlier, its center and radius would have been passed down to every subsequent region
containing the point.

Consequently, whenever the trace opens a ball at termination, it replaces at least one pending
ball. Each shared ball is opened only at its first split. Since the balls of $\mathcal F^\star$
used in these operations are distinct, the total number of balls opened is at most $|\mathcal
F^\star|\le k$. Moreover, no terminal region reports a point of $X^\star$ as uncovered. Hence,
the total number of reported outliers is at most $|V\setminus X^\star|=m$.

We next bound the cost of the trace. Each shared ball is enlarged only once, so the total increase is
at most $\sigma\sum_{A\in\mathcal F^\star}r_A=\sigma\OPT_m$. At scales $D>u$, replacing the
pending balls by a single ball does not increase their total cost. At scales $D\le u$, each
replacement costs at most $u$. Since there are at most $k$ replacements, their total additional
cost is at most $ku\le\sigma\OPT_m$.

It remains to verify that the dynamic program can realize the trace.
Every child, including a terminal one, inherits a subset of $H\cup\mathcal C$ and thus
receives at most $W$ balls. The balls opened within a subregion and its inherited shared balls
correspond to disjoint subfamilies of $\mathcal F^\star$, so every required table entry
satisfies $a+|H|\le k$. Each newly split ball belongs to $\mathcal B\setminus H$, lies entirely
in the region being subdivided, and has radius at most $r$. Thus, all choices along the trace
are considered by the dynamic program. Minimizing at each entry preserves its two indices and
cannot increase the cost. We conclude that
\[
 T[a,t]\le(1+\sigma)\OPT_m+ku\le(1+2\sigma)\OPT_m=(1+\varepsilon)\OPT_m.\qedhere
\]
\end{proof}

\subsection{Bounding the Number of Shared Balls}\label{sec33}

Lemma~\ref{lem32} requires two bounds at each subdivision, one on the number of newly split
balls and one on the total number of inherited and newly split balls. At scale $D$, we call
a shared ball $A$ \emph{large} if $r_A>D$ and \emph{small} otherwise. Whenever the trace
requires subdivision, the pending radii sum to less than $D$, so every newly split ball is
small.

\paragraph{Large shared balls.}
Consider a region $(S,z,D)$ that requires subdivision. By the stopping rule in
Section~\ref{sec32}, the enlarged shared balls leave some point of $S\cap X^\star$ uncovered.
Each inherited ball $A$ intersects $S$, whose diameter is at most $2D$. If $\sigma r_A\ge 2D$,
then $A^+$ would cover all of $S$. Thus every large shared ball satisfies $D<r_A<2D/\sigma$.

Order the large balls by their original radii $r_1\le\cdots\le r_t$. Each of the first $i$
balls intersects $S\subseteq B(z,D)$, so its center is within distance $D+r_i$ of $z$.
Hence $B(z,D+2r_i)$ covers their union. Let $s_i=\sum_{j=1}^i r_j$ and $s_0=0$.
Lemma~\ref{lem21} gives $s_i\le D+2r_i$, or equivalently, $s_i-D\ge 2(s_{i-1}-D)$.
Thus $s_i-D$ at least doubles with each additional ball. For $t\ge 2$, we have $s_2-D>D$,
so $2^{t-2}D<s_t-D\le 2r_t<4D/\sigma$. It follows that
$t\le 1+\lceil\log(4/\sigma)\rceil=O(\log(1/\varepsilon))$.

\paragraph{Small shared balls in the sampling variant.}
The same merging argument bounds the total radius of the small shared balls by $3D$.
Since their radii can be arbitrarily small, this gives no bound on their number. We first
bound how many balls become shared at each scale along a recursive path. We then bound how
many of these balls can accumulate across scales while remaining small.

Fix a path in a prefix of a trace of $\mathcal F^\star$. Let $(S,z,D)$ be the first region
subdivided at scale $D$ on this path. By the stopping rule in Section~\ref{sec32},
$\sum_{A\in\mathcal A_S}r_A<D$. Only the residual region can retain scale $D$, so the path
may include several subdivisions at this scale. Number all their pivots in order.

Just before pivot $i$, let $U$ be the set of points still unassigned in the current subdivision.
Consider the balls that were pending at the start of this subdivision and are still contained
in $U$. The pivot \emph{reaches} such a ball if its new subregion contains a point of the ball.
It \emph{splits} a reached ball if some point of the ball remains outside. Let $W_i$ be the sum
of the original radii of the balls reached and $t_i$ the number split.

Once reached, a ball either becomes shared or passes intact to a subregion of scale $D/2$.
In either case, it contributes to no later $W_j$ on this path at scale $D$. To bound the
number of splits, we set $\kappa=22$ and $K=\kappa-1=21$. In the analysis, we require each
pivot to satisfy
\begin{equation}\label{eq3}
 t_i\le \kappa\frac{W_i}{D}.
\end{equation}

\begin{lemma}\label{lem33}
Consider any prefix of a trace of $\mathcal F^\star$ that follows the stopping rule of
Section~\ref{sec32} and satisfies~\eqref{eq3} at every pivot. Along each path in this prefix, at
most $K$ balls first become shared at any given scale.
\end{lemma}

\begin{proof}
Sum over all pivots at scale $D$ on the path, including every pivot of the last subdivision
at this scale. Each reached ball was pending at the first subdivision at scale $D$ and
contributes to exactly one $W_i$. Thus $\sum_i W_i<D$, so $\sum_i t_i<\kappa$ by~\eqref{eq3}.
Each newly shared ball is counted in exactly one $t_i$, at the first pivot that reaches it. The number of such balls is therefore
at most $\kappa-1=K$.
\end{proof}

Lemma~\ref{lem33} still allows a new shared ball at every scale. Consider two small
shared balls $A$ and $B$ meeting a region of scale $D'$. Since $r_A,r_B\le D'$, we have
\[
 d(c_A,c_B)+r_B\le r_A+2D'+2r_B\le r_A+4D'.
\]
Suppose $A$ was already shared when $B$ was first split at scale $D$. If $D$ was much
larger than $D'$, increasing the radius of $A$ by a small fraction of $D$ would have
sufficed to cover $B$.

Set $\alpha=2^{-10}$. At the start of a subdivision of scale $D$, an inherited small ball $A$
\emph{protects} a pending ball $B$ if
\begin{equation}\label{eq4}
 d(c_A,c_B)+r_B\le r_A+\alpha D.
\end{equation}
A pending ball is \emph{forbidden} if at least $K$ distinct inherited small balls protect it.
The forbidden set stays fixed throughout the subdivision. A pivot radius is \emph{admissible}
if it satisfies~\eqref{eq3} and splits no forbidden ball. A subdivision is admissible if all
its pivot radii are admissible. A trace or prefix is admissible if all its subdivisions are
admissible. The algorithm samples partitions without testing these conditions.

\begin{lemma}\label{lem34}
Consider an admissible prefix of a trace of $\mathcal F^\star$ following the stopping rule
of Section~\ref{sec32}. At any region reached by the prefix, let $H$ be the inherited balls and
$H_s$ the small balls in $H$. Let $\mathcal C$ be the newly split balls if the subdivision
has been made, and take $\mathcal C=\emptyset$ otherwise. Then
$|H_s|+|\mathcal C|\le 14K-1=293$. If the region requires subdivision, we also have
$|H|+|\mathcal C|\le W$, where $W=294+\lceil\log(8/\varepsilon)\rceil$.
\end{lemma}

\begin{proof}
Let $D'$ be the scale of the current region. Group the balls in $H_s\cup\mathcal C$ by the
scale $D$ of their first split. Lemma~\ref{lem33} bounds each group by $K$, including the
group at scale $D'$ even if the current subdivision has already been made. Every ball in
these groups meets the current region and has radius at most $D'$.

Suppose $B$ was first split at scale $D\ge 4D'/\alpha=2^{12}D'$ and $A$ at a strictly
larger scale. Since $A$ meets the current region, it was inherited when $B$ was first
split and was small then because $r_A\le D'\le D$. Both balls meet the current region, so
$d(c_A,c_B)+r_B\le r_A+4D'\le r_A+\alpha D$. Thus $A$ protected $B$ at that split.

The only possible first-split scales in $[D',2^{12}D')$ are $2^jD'$ for $j=0,\ldots,11$,
so these scales contribute at most $12K$ balls. If any group remains, choose the smallest remaining scale $D$ and a
ball $B$ in that group. All balls from strictly larger scales protected $B$ at its first
split. These groups together contain at most $K-1$ balls, since otherwise $B$ would
have been forbidden. Including
the chosen group gives at most $12K+K+(K-1)=14K-1$ small balls, even at terminal regions.
Adding at most $1+\lceil\log(4/\sigma)\rceil$ large balls gives the joint bound
whenever the region requires subdivision.
\end{proof}

The logarithmic dependence on $1/\varepsilon$ is tight for this sharing rule in the worst
case over admissible traces. Appendix~\ref{appA} gives a family of tree metrics in which a
two-point region requiring further subdivision inherits $\Omega(\log(1/\varepsilon))$ large
balls along an admissible trace.

For the sampling analysis, the key point is that Lemma~\ref{lem34} bounds $|H_s|$ before
we choose the next partition, without assuming that an admissible continuation exists.

\subsection{Sampling the Partitions}\label{sec34}

The algorithm samples partitions without knowing which radii are admissible. For
$r=r_{\max}$, we show that one copy of the recursive construction contains an
admissible trace for a fixed component with probability at least $1/2$.

\paragraph{Sampling a partition.}
Each copy of a region starts with the preliminary halvings of Section~\ref{sec31}.
These preserve the pending and inherited balls and can only lower the cost of covering
$S$ at termination. We use the resulting scale $D$ for the table and the stopping rule.
Singletons and regions with $D\le u$ require no sampling.

Otherwise, the copy makes several independent \emph{attempts} to partition $S$.
Each attempt runs Algorithm~\ref{alg1} once, using a single draw or a \emph{scan} of
candidate radii per pivot. Each completed attempt generates fresh copies of its children.

To measure density, let $M=\max_{x\in S}|S\cap B(x,D/2^\nu)|$, where $\nu=6$.
Section~\ref{sec5} uses the same density rule on auxiliary sets.
Let $b=|S|/M$ and let $B=2^q$ be the smallest power of two at least $\max\{2,b\}$,
so $b\le B\le 2b$. For the grid of radii, take the smallest power of two $J\ge256n$
and set
\[
 R_j=D(2^{-\nu}+j/J),\qquad 0\le j<N_\nu,\qquad N_\nu=(1/2-2^{-\nu})J.
\]

For $B\le 8$, a single pivot suffices, since every radius on the grid captures at least
$M\ge |S|/8$ points around it. We draw one index uniformly from $\{0,\ldots,J/2-1\}$
and declare failure if it falls outside the grid.

For $B>8$, we continue choosing pivots while the maximum local density is at least
$M/B$, keeping $M$ and $B$ fixed throughout the attempt. At each pivot, we scan the grid
in increasing order, accepting each index independently with probability $p=9q/J$ until
the first success.

\begin{algorithm}[!htb]
\small
\caption{Sampling a partition of $(S,z,D)$}\label{alg1}
\noindent\textbf{Input:} A region $(S,z,D)$ and parameters $\nu,M,B=2^q,J$ as above\\
\textbf{Output:} A partition into subregions, or failure
\begin{enumerate}[label={\footnotesize\arabic*:},leftmargin=1.5em,nosep]
 \item $U\gets S$, $\mathcal P\gets\emptyset$
 \item \textbf{while} $U\ne\emptyset$ \textbf{do}
 \item \hspace*{1.5em}Choose $x\in U$ of maximum local density, breaking ties in a fixed order.
 \item \hspace*{1.5em}Set $a\gets |U\cap B(x,D/2^\nu)|$.
 \item \hspace*{1.5em}\textbf{if} $a<M/B$ \textbf{then break}
 \item \hspace*{1.5em}\textbf{if} $B\le 8$ \textbf{then}
 \item \hspace*{3em}Draw $j$ uniformly from $\{0,\ldots,J/2-1\}$. If $j\ge N_\nu$, \textbf{return} failure
 \item \hspace*{1.5em}\textbf{else}
 \item \hspace*{3em}Scan $0,\ldots,N_\nu-1$ in order, accepting each index independently with probability $9q/J$.
 \item \hspace*{3em}Stop at the first accepted index $j$. If none is accepted, \textbf{return} failure.
 \item \hspace*{1.5em}\textbf{end if}
 \item \hspace*{1.5em}$T\gets U\cap B(x,R_j)$
 \item \hspace*{1.5em}Add $(T,x,D/2)$ to $\mathcal P$ and set $U\gets U\setminus T$
 \item \hspace*{1.5em}\textbf{if} $B\le 8$ \textbf{then break}
 \item \textbf{end while}
 \item \textbf{if} $U\ne\emptyset$ \textbf{then} add $(U,z,D)$ to $\mathcal P$
 \item \textbf{return} $\mathcal P$
\end{enumerate}
\end{algorithm}

For $B>8$, each scan starts with at least $M/B$ unassigned points within distance
$D/2^\nu$ of its pivot. A successful scan removes all of them. These sets are disjoint
across scans, including a possible final failed scan. Thus one attempt uses at most
$|S|B/M=bB\le B^2$ scans and produces at most $B^2+1$ children including the residual region.

\paragraph{Admissible radii.}
For $r=r_{\max}$, fix an admissible prefix reaching a region $(S,z,D)$ that requires
subdivision. For each inherited small ball $A\in H_s$, let $\mathcal P_A$ be the pending
balls it protects. Since $B(c_A,r_A+\alpha D)$ covers $A$ and all of $\mathcal P_A$,
Lemma~\ref{lem21} gives $\sum_{B\in\mathcal P_A}r_B\le\alpha D$. Each forbidden ball
belongs to at least $K$ such families, so the set $\mathcal P_f$ of forbidden balls satisfies
\[
 K\sum_{B\in\mathcal P_f}r_B
 \le\sum_{A\in H_s}\sum_{B\in\mathcal P_A}r_B\le |H_s|\alpha D.
\]
By Lemma~\ref{lem34}, $|H_s|\le 293$ before sampling, so the total forbidden radius
is at most $293\alpha D/K$. The extra radius $\alpha D$ is used only in this comparison.

\begin{lemma}\label{lem35}
For $\nu=6$, after any sequence of admissible radii within this region, the next pivot,
if needed, has at least $5J/32$ admissible indices.
\end{lemma}

\begin{proof}
Fix the next pivot $x$ and the unassigned points $U$. A pending ball $A\subseteq U$
is split precisely for $R_j\in[\min_{v\in A}d(x,v),\max_{v\in A}d(x,v))$.
This interval has length at most $2r_A$ and contains at most $2Jr_A/D+1$ grid values.
If $f$ forbidden balls remain, at most $2J\cdot293\alpha/K+f$ indices split one of them.

For the other indices, forbidden balls contribute only to the right-hand side
of~\eqref{eq3}. Each ball of radius at least $D/22$ that the pivot reaches contributes
at least one to the right and at most one to the left. Thus any violation persists
after we discard both types of balls.

List the remaining balls with $\min_{v\in A}d(x,v)<D/2$ as $A_1,\ldots,A_h$ in order
of nondecreasing minimum distance. To reuse the count in Appendix~\ref{secCharge}, let $a_i$
be the cost of $A_i$ divided by $D$ and $s_i=\sum_{\ell=1}^i a_\ell$ with $s_0=0$. Suppose
$s_h\le s_{\max}$ and the interval splitting $A_i$ has length at most $cDa_i$,
so at most $cJa_i+1$ indices split $A_i$.

For an index violating~\eqref{eq3} without splitting a forbidden ball, let $\tau$ count the
balls in this list that it splits. Charge $1/\tau$ to each of them. If $A_i$ is split, the
pivot reaches $A_1,\ldots,A_i$. The violation implies $\tau>\kappa s_i$, hence
$\tau\ge\lfloor\kappa s_i\rfloor+1$. Thus the number of such indices divided by $J$ is at most
\begin{equation}\label{eqcharge}
 \sum_{i=1}^h\frac{ca_i+1/J}{\lfloor\kappa s_i\rfloor+1}
 \le c\int_0^{s_{\max}}\frac{dt}{\lfloor\kappa t\rfloor+1}+\frac hJ.
\end{equation}
The integrand is nonincreasing, so the sum over right endpoints is bounded by the integral.

For MSR, $a_i=r_{A_i}/D$, $c=2$, and $\kappa=22$. The listed balls have diameter less
than $2D/22$, so their union lies in $B(x,D/2+2D/22)=B(x,13D/22)$. Lemma~\ref{lem21}
gives $s_h\le s_{\max}=13/22$, which also holds for $h=0$. With $H_j=\sum_{i=1}^j 1/i$,
the integral term in~\eqref{eqcharge} is $2H_{13}/22$, where $H_{13}<3.181$.
Since $f+h\le k\le n$ and $N_6=31J/64$, the number of admissible indices divided by $J$ is at least
\[
 \frac{31}{64}-\frac{2H_{13}}{22}-\frac{2\cdot293}{21\cdot1024}-\frac1{256}
 >\frac5{32}.\qedhere
\]
\end{proof}

\paragraph{Success probability.}
For $B\le 8$, Lemma~\ref{lem35} implies that a single attempt produces an admissible
partition with probability at least $(5J/32)/(J/2)=5/16$. For $B>8$, multiplying a constant probability over many pivots could give
an exponentially small bound. Instead, we compare complete sequences of choices.

An auxiliary process skips inadmissible indices. For a completed auxiliary history,
let $F$ count, over all scans, the inadmissible indices skipped before the accepted
index in each scan. To reproduce this history,
Algorithm~\ref{alg1} must reject all $F$ trials, incurring a probability factor of $(1-p)^F$. Each skipped index would either split a forbidden ball or violate~\eqref{eq3}.
In either case, it would split at least one pending ball. Charge the index to any such ball.
The larger radius accepted at that pivot reaches the ball, so no later scan can
charge it. By the interval bound in the proof of Lemma~\ref{lem35} and the stopping
rule, $F\le\sum_{A\in\mathcal A_S}(2Jr_A/D+1)\le 2J+n$.

\begin{lemma}\label{lem36}
Suppose $B>8$ and at least $5J/32$ indices are admissible at every scan following admissible
choices. In an auxiliary process, skip inadmissible indices and accept each admissible index
independently with probability $p=9q/J$. If every completed auxiliary history skips at most
$2J+n$ inadmissible indices, the original attempt produces an admissible partition with
probability at least $B^{-27}/4$.
\end{lemma}

\begin{proof}
Fix a completed auxiliary sequence of accepted indices. The tie-breaking rule determines
all pivots. Both processes assign the same probabilities to the admissible trials.
The original process must also reject the $F$ skipped indices independently, so its
probability of this sequence is $(1-p)^F$ times the auxiliary probability.

We first bound the probability that the auxiliary process completes the partition.
Given the preceding choices, a scan exhausts the grid with probability at most
$(1-p)^{5J/32}\le e^{-45q/32}\le B^{-2}$. With at most $B^2$ scans, the conditional
success bounds give completion probability at least $(1-B^{-2})^{B^2}\ge e^{-4/3}>1/4$,
using $\ln(1-y)\ge-y/(1-y)$ for $0\le y<1$.

Using $F\le 2J+n$, $q\le n$ and $J\ge256n$ gives
\[
 -F\ln(1-p)\le\frac{Fp}{1-p}\le\frac{9\cdot513}{247}\,q
 =\frac{243}{13}\,q<27q\ln 2.
\]
Thus $(1-p)^F\ge B^{-27}$. Summing over the disjoint completed histories
proves the bound.
\end{proof}

An admissible partition advances the trace by one step. To continue the trace, we need
at least one successful copy of every child.

Each copy requiring sampling makes three independent attempts for $B\le 8$ and
$4B^{27}$ for $B>8$. For every completed attempt, admissible or not, we generate
three copies per child in the first case and $2q+3$ in the second, using the parent's
$q$. Each child computes its own parameters. All trials use fresh independent bits.
The terminal choices remain available even if every attempt fails.

\begin{lemma}\label{lem37}
Given any fixed admissible history leading to a region, a fresh copy at that region contains an
admissible continuation of the trace with probability at least $1/2$.
\end{lemma}

\begin{proof}
We induct on $|S|$. If the trace stops at $S$, its choice is always available.
Otherwise, every child is smaller by Section~\ref{sec31}. Fix the full local history
of a completed admissible attempt before exposing any random bits in its children.
This fixes the pending and inherited balls in each child. By induction, each fresh
child copy succeeds independently with conditional probability at~least~$1/2$.

For $B\le 8$, there are at most two children. By a union bound, the conditional probability
that every child has a successful copy is at least $1-2\cdot2^{-3}=3/4$. The three attempts use disjoint randomness,
including their descendants. All three fail with probability at most
$(1-(5/16)(3/4))^3=(49/64)^3<1/2$.

For $B>8$, a union bound gives probability at most $(B^2+1)2^{-(2q+3)}\le 1/4$
that some child lacks a successful copy. By Lemma~\ref{lem36}, each attempt thus
succeeds together with its descendants with probability at least $3B^{-27}/16$.
All $4B^{27}$ independent attempts fail with probability at most $e^{-3/4}<1/2$.
\end{proof}

For $0<\delta<1/2$, at each component root we take the entrywise minimum over $s=\lceil\log(n/\delta)\rceil$
independent copies. For $r=r_{\max}$, Lemma~\ref{lem37} and a union bound over all components
give failure probability at most $n2^{-s}\le\delta$. All probabilities refer to the optimal
cover fixed before sampling.

\begingroup
\setlength{\parskip}{2.5pt plus 1pt minus 1pt}
\paragraph{Size of the construction.}
Starting with one copy per component root, we track how the scale and local densities
decrease from a region to its children.

\begin{lemma}\label{lem38}
For each guess $r$, starting with one copy per component root generates
$O(n^{270}\varepsilon^{-30})$ copies and attempts in total, including failures, for every
outcome of the sampling.
\end{lemma}

\begin{proof}
We measure local density at six radii, from $D/2$ down to $D/64$. For a pivot child,
halving the scale shifts these radii by one position, so successive factors cancel in
the product of densities. When $B>8$, the residual child keeps the same scale, but its maximum local density at
radius $D/64$ drops by a factor of at least $B$. Accordingly, for each nonempty region
$(S,z,D)$ define
\[
 M_i=\max_{x\in S}|S\cap B(x,D/2^i)|\quad (1\le i\le 6),
 \qquad \Gamma(S,D)=\frac{2D}{u}\,|S|\prod_{i=1}^6 M_i.
\]
Only scales above $u$ are halved, so $D>u/2$ and $\Gamma\ge 1$. Preliminary halvings can
only decrease $\Gamma$. At a sampling step, $M_6=M$ and $\Gamma\ge 2|S|\ge B$.

We show that the sum of $\Gamma^{30}$ over all child copies generated by all attempts
is at most half its value at the parent.
For a child $U$ at scale $D_U$, put $x_U=\Gamma(U,D_U)/\Gamma(S,D)$ before further
halvings. Since the densities cannot increase, $x_U\le |U|/|S|$, giving $\sum_U x_U\le 1$
for each completed partition. For a pivot child, $|U|\le M_1$ and the new densities
satisfy $M_i'\le M_{i+1}$ for $i<6$ and $M_6'\le M_6$. Cancelling the common factors gives
$x_U\le M_6/(2|S|)=1/(2b)$.

For $B\le 8$, the pivot takes at least $M\ge |S|/8$ points, so the residual child has ratio
at most $7/8$. The pivot child has ratio at most $1/2$. The three attempts and three copies
per child contribute at most $9(2^{-30}+(7/8)^{30})<1/2$ to $\sum_U x_U^{30}$.

For $B>8$, every pivot child has ratio at most $1/B$, and so does the residual child
because $M_6'<M_6/B$. Thus $\sum_U x_U^{30}\le B^{-29}\sum_U x_U\le B^{-29}$ for each
partition. Including every attempt and copy gives at most
$4B^{27}(2q+3)B^{-29}=4(2q+3)/B^2\le 11/64$, since $(2q+3)2^{-2q}$ decreases for $q\ge4$.

One copy and all its local attempts, including failures, contribute at most $c\Gamma^{30}$
for an absolute constant $c$. In both cases the sum over all direct child copies satisfies
$\sum_U\Gamma(U,D_U)^{30}\le\Gamma^{30}/2$. By induction on $|S|$, the total number of
copies and attempts is at most
\[
 c\Gamma^{30}+2c\sum_U\Gamma(U,D_U)^{30}\le 2c\Gamma^{30}.
\]
At a component root, $\Gamma\le 4n\lceil k/\sigma\rceil |S|^7$. Summing over the disjoint
components and using $\sum_S |S|^{210}\le n^{210}$ and $k\le n$ proves the claim.
\end{proof}
\endgroup

\subsection{Generating the Partitions Deterministically}\label{secDet}

We keep the tables of Section~\ref{sec32} with $K=21$ and
$W=294+\lceil\log(8/\varepsilon)\rceil$. For the small-ball bound in Section~\ref{sec33},
a trace following the stopping rule needs only two properties.
\begin{enumerate}[label=(\roman*),nosep,leftmargin=*]
\item Along a path at most $21$ balls first become shared at any one scale.
\item At scale $D$ no pending ball protected by at least $21$ inherited
balls of radius at most $D/4096$ is split.
\end{enumerate}
Call an inherited ball of radius at most $D/4096$ \emph{tiny}.
Let $D'$ be the scale of the current region. By (i), each group in the proof of
Lemma~\ref{lem34} has size at most $K$. For a split
at scale $D\ge4096D'$, the balls counted from earlier scales have radii at most
$D'\le D/4096$. They are tiny and protect the split ball by~\eqref{eq4},
so (ii) allows at most $K-1$ of them in total. Thus
$|H_s|+|\mathcal C|\le12K+K+(K-1)=293$, also when $\mathcal C=\emptyset$
before the next subdivision.

Algorithm~\ref{alg2} generates partitions without knowing the optimal cover.
To prove that its lists contain a suitable trace, we traverse a fixed auxiliary
tree three times. First, working from the root down, we fix a comparison family
at each node and derive candidate sets of allowed symbols for its pivots.
Next, working from the leaves up, we find seeds at each node that work for
all its candidate sets and can reach a good seed of each child. Finally,
we follow a trace from the root down. Only then do we use the inherited
tiny balls to select one set per pivot.

\paragraph{Fixing the pivots.}
At $(S,z,D)$, we call the ordered list of pivots for one subdivision a \emph{batch}.
We fix this list before choosing radii, using only $D$ and an auxiliary set
$S\subseteq E\subseteq B(z,D)$. Initially $E=S$ at each
component root. We use every pivot, even one outside $S$ or already
assigned. Each point of $S$ goes to the first pivot covering it, if any.

We apply the density rule of Algorithm~\ref{alg1} with $\nu=6$ and $M,b,B=2^q$
computed on $E$. Starting with $U=E$, we choose a maximum-density pivot
$x_i$ in $U$, record $E'_i=U\cap B(x_i,D/2)$ and delete only $U\cap B(x_i,D/64)$
from $U$. For $B\le8$ we stop after one pivot. Otherwise we continue until
$U$ empties or its maximum local density falls below $M/B$. This fixes
$d\le B^2$ pivots before we choose any radii.

Earlier pivots cover all earlier deletions. Thus the part assigned to $x_i$
lies in $E'_i$ and uses $x_i,D/2,E'_i$. The residual part lies in the final
$U$ and uses $z,D,U$. We recurse on nonempty parts without preliminary halvings.

In the auxiliary tree we keep every pivot child. We include a residual
child exactly when $U\ne\emptyset$. Retaining even children with empty
actual parts fixes this tree down to $D\le u$ before we choose any radii. Each step halves $D$ or
strictly shrinks the auxiliary set at the same scale, so recursion terminates
even if a child retains all of $S$.

\paragraph{Choosing radii for a batch.}
A pivot ball \emph{reaches} $A$ if it meets $A$ and \emph{cuts} it if it also
misses a point of $A$. We test the whole ball regardless of $S$. Only a cut at
first contact can split a pending ball. If $22r_A/D\ge1$, $A$ pays for its own split.
We charge splits of \emph{light} balls ($r_A<D/22$) to balls reached at a common
lower bound on the radius. Some may no longer be pending. By~\eqref{eq4},
every ball protected by a tiny ball is light.

For comparison balls, we use the geometric condition~\eqref{eq4} for protection
even when a ball is no longer pending. On the grid of Section~\ref{sec34},
let $J$ be the least power of two at least $\max\{4096,256n\}$.
Take $h$ to be the least power of two at least $\max\{4,2q\}$.
Then $h\le J/64$ and $d\le B^2\le N=2^h\le B^4$.

If each pivot allows half the symbols, only a $2^{-d}$ fraction of words
work for the batch. We need a fraction of at least $N^{-O(1)}$, even for
large $d$. We must also be able to select a set of symbols at each pivot
\emph{after} learning the inherited tiny balls, without changing later charges.

\begin{lemma}[Radius choices]\label{lemLists}
Let $x_1,\ldots,x_d$ be fixed pivots at scale $D$. Take $N=2^h\ge d$
where $h$ is a power of two with $4\le h\le J/64$. In $\poly(n,N)$ time we can list
$N^5$ tuples of $d$ maps, one per pivot, from a common alphabet of
$JN^2$ symbols to grid radii. Repetitions are allowed.

Fix any subfamily $\mathcal D_1$ of the light balls of $\mathcal F^\star$
contained in $E$. For one tuple there are thresholds $\rho_i$ and
between one and $15$ sets of allowed symbols per pivot. Write
\[
 \mathcal R_i=\{A\in\mathcal D_i:A\cap B(x_i,\rho_i)\ne\emptyset\},
 \qquad \mathcal D_{i+1}=\mathcal D_i\setminus\mathcal R_i .
\]
Every allowed radius at $i$ is at least $\rho_i\ge D/64$.
Each set has relative size at least $N^{-5}$, and any product of one
set per pivot has relative size at least $N^{-9000}$. For any family of
at most $293$ tiny balls, one can select a set per pivot so that each
symbol in the chosen set at $i$ gives a radius cutting at most
$(22/D)\sum_{A\in\mathcal R_i}r_A$ members of $\mathcal D_i$ and
no member of $\mathcal D_i$ protected by at least $21$ of these tiny balls.
\end{lemma}

\begin{proof}
Write $v_i$ for the fraction of symbols in any one allowed set at pivot~$i$.
We bound the total loss $-\sum_i\log v_i$ by counting how often each ball can
rule out a choice of radius.

\emph{Encoding the radii.}
Divide the grid into windows of $L=J/(64h)$ consecutive indices, numbered
from zero. To choose starting windows $B_1,\ldots,B_d$, evaluate each
polynomial of degree at most four over $\mathbb F_N$ at $d$ distinct arguments.
Let $B_i$ count leading zeros in the $i$th value's $h$-bit representation,
capped at $h-1$. This lists $N^5$ tuples in $\poly(n,N)$ time, including
constructing the field by testing monic binary polynomials for irreducibility
by trial division. By interpolation, a uniformly random polynomial gives five-wise independent
starts with $\Pr[B_i\ge j]=2^{-j}$ for $0\le j<h$.

A symbol consists of $U\in\{0,\ldots,J-1\}$ and $h$ base-four digits.
Let $T$ count the leading zero digits. If $T<h$, use index
$(B_i+T)L+(U\bmod L)$, giving a radius below $3D/64$.
If $T=h$, use $U$ itself, sending invalid indices to zero.
These maps are independent of $\mathcal D_1$.

\emph{Choosing the starts before the thresholds.}
Fix $\mathcal D_1$. Define $\mathcal S_i$ to contain exactly those balls
$A\in\mathcal D_1$ that every earlier pivot $x_j$ misses at the first radius
of its starting window $B_j$. We will choose each $\rho_j$ at least as
large as this first radius.
Thus $\mathcal D_i\subseteq\mathcal S_i$, and the starts alone determine
$\mathcal S_i$. This lets us bound the loss before choosing any $\rho_j$.

For fixed starts, let $z_i$ be the expected number of balls in $\mathcal S_i$
cut at $i$ by a fresh uniform symbol, counting zero when $T=h$.
Fix $A\in\mathcal D_1$ and put $w_A=(2Jr_A/D+1)/L$. At each pivot, at most
$Lw_A$ grid indices cut $A$. For a uniformly random polynomial, let $p_i$ be
the probability that the first radius of window $B_i$ reaches $A$,
and put $s_i=\sum_{j<i}p_j$.

Why use five-wise independence? Conditioning on $B_i$ fixes the distribution
of the radius at $i$ and leaves the earlier reach indicators four-wise
independent. A fourth-moment bound gives
$\Pr[A\in\mathcal S_i\mid B_i]\le f(s_i)$, where $f(0)=1$ and
$f(s)=\min\{1,4/s^2\}$ for $s>0$. Averaged over $B_i$, the probability of
cutting $A$ with $T<h$ is at most $3w_A(p_i+2^{-h})$. Appendix~\ref{secLoss}
proves both estimates. Together they bound $A$'s contribution to
$\mathbb E\sum_i z_i$ by
\[
 3w_A\sum_i f(s_i)(p_i+2^{-h})\le18w_A,
 \qquad\text{since }\ \sum_i p_i f(s_i)\le1+\int_0^\infty f(s)\,ds=5
 \ \text{ and }\ d\le2^h .
\]
Since $B(z,D)$ covers $\mathcal D_1$, Lemma~\ref{lem21} gives
$\sum_A r_A\le D$, so $\sum_A w_A\le(2J+n)/L\le129h$.
Thus $\mathbb E\sum_i z_i\le18\cdot129h<2400h$. Fix a tuple attaining
$\sum_i z_i\le2400h$.

\emph{Fixing the allowed sets.}
At pivot $i$, call a radius safe if it cuts no ball of $\mathcal D_i$.
Scan windows $B_i,\ldots,B_i+h-1$ in order. Skip each window until at least half
the indices in a window are safe. Let $j_i$ count the skipped windows.

If $j_i<h$, take $\rho_i$ to be the first radius in window $B_i+j_i$.
For $0<j_i<h$, allow all symbols with $T=j_i$ giving a safe radius.
For $j_i=0$, allow \emph{every} safe choice with $T<h$. This last
step avoids paying a constant loss at every pivot.

If all $h$ windows fail, put $j_i=h$. Appendix~\ref{secCharge} gives
$15$ separated groups of $J/2048$ indices and a common threshold
$\rho_i\ge D/16$. Every radius in every group is at least $\rho_i$ and
cuts at most $(22/D)\sum_{A\in\mathcal R_i}r_A$ current balls.
Each group defines one allowed set by requiring $T=h$ and $U$ in the group.
In both cases remove $\mathcal R_i$ using $\rho_i$ alone.

\emph{Bounding the total loss.}
Every skipped window contains more than $L/2$ indices cutting current balls.
Their radii lie below $\rho_i$ by the window order if $j_i<h$ and
by $3D/64<D/16\le\rho_i$ otherwise. Every ball cut in a skipped window
is removed at this pivot. Hence $A$ accounts for at most $Lw_A$
such indices over the whole batch. Thus $\sum_i j_i\le2\sum_A w_A\le258h$.

For $0<j_i<h$, at least half of the symbols with $T=j_i$ are safe,
so $v_i\ge(3/8)4^{-j_i}$. For $j_i=h$ each group gives $v_i=4^{-h}/2048$.
In either case $-\log v_i\le5j_i$ since $h\ge4$.
For $j_i=0$, we have $v_i\ge3/8$. A rejected symbol either has $T=h$
or cuts a ball in $\mathcal D_i\subseteq\mathcal S_i$, so
$1-v_i\le4^{-h}+z_i$. Thus $v_i\ge N^{-5}$ in every case.
Using $-\log v\le3(1-v)$ on $[3/8,1]$ and $d\le2^h$, we get
\[
 -\log\prod_i v_i\le5\sum_i j_i+3\sum_i(z_i+4^{-h})<9000h.
\]
Since $N=2^h$, this gives $\prod_i v_i\ge N^{-9000}$ for every choice of one set per pivot.

\emph{Choosing a set after the tiny balls are known.}
Only the case $j_i=h$ needs a choice. Each tiny ball $A$ protects only
balls in $B(c_A,5D/4096)$ by~\eqref{eq4}. Radii cutting any of them lie
in an interval of length at most $10D/4096$, shorter than the gap between
groups. Since $293<15\cdot21$, some group is affected by fewer than $21$
tiny balls. Selecting it respects protection and leaves $\rho_i$,
$\mathcal R_i$ and all later comparison families unchanged.
\end{proof}

\newpage
\paragraph{Counting first splits.}
Fix a path. At its first node of scale $D$, let $\mathcal A_0$ consist of
the balls of $\mathcal F^\star$ contained in the auxiliary set $E_0$ there.
Start with its light balls as $\mathcal D_1$. At a residual child, continue
with $\mathcal D_{d+1}$. Its members lie in the final $U$ since each deletion
uses radius $D/64\le\rho_i$. At a pivot child the scale halves and we start
afresh. This fixes the tuples, thresholds and allowed sets throughout the
auxiliary tree before we choose seeds.

Within a batch, let $P_i$ consist of the pending light balls untouched by
the first $i-1$ pivots. Along any prefix of allowed radii at this scale,
we have $P_i\subseteq\mathcal D_i\subseteq\mathcal S_i$. Lemma~\ref{lemLists}
uses the second inclusion to bound the loss. We use the first to charge
actual splits to the comparison family. It holds at the start of the scale.
For any allowed radius $R_i\ge\rho_i$, every ball in $P_i\cap\mathcal R_i$
has an unassigned point reached by $R_i$. Hence
\[
  P_{i+1}\subseteq P_i\setminus\mathcal R_i
  \subseteq\mathcal D_i\setminus\mathcal R_i=\mathcal D_{i+1}.
\]
At a residual child, $P_{d+1}$ becomes the new pending light family.
Even a comparison ball that is no longer pending can pay for a split,
but only at the pivot that removes it.

Suppose each batch so far has at most $293$ tiny inherited balls and uses
sets selected for them by Lemma~\ref{lemLists}. A first light split at $i$
cuts a member of $P_i$, so the lemma gives (ii) and charges at most
$(22/D)\sum_{A\in\mathcal R_i}r_A$ such splits to pivot~$i$.
The $\mathcal R_i$ are disjoint across all batches at this scale on the path.
Each nonlight ball pays for its own first split. If $|\mathcal A_0|\ge2$,
the total number of first splits is at most
$(22/D)\sum_{A\in\mathcal A_0}r_A<22$ by Lemma~\ref{lem21}, since
$E_0$ lies in a ball of radius $D$. Otherwise at most one split is possible.
This proves (i).

\paragraph{One list of walks for radii and children.}
Use the same seed space $\Omega=\mathbb Z_Q^2$ everywhere, where $Q$ is the
least power of two with $Q^2\ge J(2n)^8$. Since $N\le B^4\le(2n)^4$,
the first $\log(JN^2)$ bits of a uniform seed give a uniform symbol
of Lemma~\ref{lemLists}. On $\Omega$ take the 8-regular Margulis--Gabber--Galil
graph~\cite{GG81} with second adjacency eigenvalue at most
$5\sqrt 2$~\cite[Theorem~8.2]{HLW06}. Add eight stay-put choices at each
vertex. The resulting transition matrix $P$ has norm less than $19/20$
on mean-zero functions, since all its eigenvalues lie in $[0,1]$
and $(1+5\sqrt 2/8)/2<19/20$.

We try every seed at each component root. At a copy with seed $\omega$,
list all $M'=16^{128h}$ labeled walks of length $128h$ from $\omega$,
retaining repeated endpoints. Let $\pi$ project an endpoint to its symbol.
We use a hitting set for combinatorial rectangles in $[M']^d$ of relative
size at least $\xi=N^{-9001}$. The construction of Linial, Luby, Saks and
Zuckerman~\cite{LLSZ97} takes time $\poly(M'd/\xi)=B^{O(1)}$.

\begin{algorithm}[!htb]
\small
\caption{Deterministic partition generator}\label{alg2}
\noindent\textbf{Input:} A region $(S,z,D)$ with $|S|>1$ and $D>u$, auxiliary set $E$ and seed $\omega$\\
\textbf{Output:} Candidate partitions and the copies available to each child
\begin{enumerate}[label={\footnotesize\arabic*:},leftmargin=1.5em,nosep]
 \item Apply the density rule to $E$ to obtain pivots $x_1,\ldots,x_d$, sets $E'_i$ and final set $U$.
 \item Compute $h,N$ and list the tuples of maps from Lemma~\ref{lemLists}.
 \item List the endpoints $y_1,\ldots,y_{M'}$ of all labeled walks of length $128h$ from $\omega$.
 \item Construct the hitting set $\mathcal L\subseteq[M']^d$ for density $\xi$.
 \item \textbf{for each} tuple $(f_1,\ldots,f_d)$ of maps \textbf{do}
 \item \hspace*{1.5em}\textbf{for each} word $(a_1,\ldots,a_d)\in\mathcal L$ \textbf{do}
 \item \hspace*{3em}Set $R_i\gets f_i(\pi(y_{a_i}))$ for every pivot $i$.
 \item \hspace*{3em}Assign each $v\in S$ to the first $x_i$ with $d(v,x_i)\le R_i$, if any.
 \item \hspace*{3em}For each nonempty part $S_i$ assigned to $x_i$, form $(S_i,x_i,D/2)$ with $E'_i$.
 \item \hspace*{3em}If the unassigned set $T$ is nonempty, form $(T,z,D)$ with $U$.
 \item \hspace*{3em}Record the partition into these nonempty parts.
 \item \hspace*{3em}For each child, create one copy with seed $y_j$ for each $j\in[M']$.
 \item \hspace*{1.5em}\textbf{end for}
 \item \textbf{end for}
\end{enumerate}
\end{algorithm}

The word selects the radii, but each child can use any endpoint in the full
list as its seed. As in Section~\ref{sec32}, we minimize each child's table
entrywise over its copies before merging. Thus we never enumerate combinations
of seeds across children.
See \hyperref[secImpl]{Appendix~\ref*{appE}} for implementation details.

\begin{lemma}\label{lemDsize}
For each guess the copies and lists can be generated in $(n/\varepsilon)^{O(1)}$ time.
\end{lemma}
\begin{proof}
Use $\Gamma$ from Lemma~\ref{lem38} on the auxiliary sets.
For each pivot child $|E'_i|\le M_1$ and its six densities are bounded
by $M_2,\ldots,M_6,M_6$, respectively. Cancellation gives a potential
ratio at most $1/(2b)\le1/B$, even if the $E'_i$ overlap.
For the residual child the ratio is at most $7/8$ if $B\le8$ by
deletion of $M$ points, and at most $1/B$ otherwise by the density drop.

Each of the $N^5$ tuples gives $\poly(M'd/\xi)$ words with at most
$(d+1)M'$ child copies per word. Since $M'=N^{512}$ and $N\le B^4$,
there are at most $B^c$ child copies for an absolute $c$.
Choose a constant $p>c$ with $8^c(7/8)^p\le1/2$ and $8^{c-p}\le1/2$.
The sum of the $p$th powers of the ratios is then at most $1/2$ in
both cases. As $\Gamma\ge1$, each root generates at most $2\Gamma^p$
copies. The root potential is polynomial in $n/\varepsilon$.
Both the root seed count and the work per copy, including tabulating
the maps, are polynomial in $n$.
\end{proof}

\begin{lemma}\label{lemDtrace}
For $r=r_{\max}$ each component has a trace as in Lemma~\ref{lem32}
with $K=21$ and $W=294+\lceil\log(8/\varepsilon)\rceil$.
\end{lemma}
\begin{proof}
\textbf{Good seeds (bottom up).} All seeds are good at leaves.
At each internal node we test the preimages under $\pi$ of all its allowed
sets and the good seed set of each auxiliary child. A seed is good if for every such
$A$ the fraction of walks ending in $A$ differs from $|A|/|\Omega|$
by at most $N^{-7}$. These tests are only for the analysis.
We test the sets separately, so even with $15$ choices at each pivot
we need at most $15d$ tests for the allowed sets.

At a uniform starting seed this fraction is $(P^{128h}\mathbf 1_A)(\omega)$.
Its mean is $|A|/|\Omega|$ and its variance is at most
$(19/20)^{256h}\le N^{-18}$ by applying the norm bound to the centered
indicator. Chebyshev's inequality and a union bound over at most
$15d+d+1\le17N$ tests give failure probability at most
$17N^{-3}<1/2$. Thus more than half the seeds are good at every node.
From a good seed the fraction of walks reaching a good seed of
each given child exceeds $1/2-N^{-7}>0$.

The good seed sets are now fixed throughout the auxiliary tree, independently
of the actual regions and inherited balls along the trace.

\textbf{Constructing the trace (top down).}
Start with a good root seed and follow the stopping rule of
Section~\ref{sec32}. Before each subdivision, apply (i) and (ii) to the
current prefix with $\mathcal C=\emptyset$. At most $293$ inherited balls
are tiny. Apply Lemma~\ref{lemLists} to select one allowed set per pivot
for these balls.

Let $A_i\subseteq\Omega$ be the preimage of the selected set at pivot $i$
and let $I_i=\{j\in[M']:y_j\in A_i\}$ index the walks ending in $A_i$.
Since the current seed is good and $|A_i|/|\Omega|\ge N^{-5}$,
\[
   \frac{|I_i|}{M'}\ge \frac{|A_i|}{|\Omega|}-N^{-7}
   \ge (1-N^{-2})\frac{|A_i|}{|\Omega|}.
\]
By the product bound in Lemma~\ref{lemLists}, the rectangle
$I_1\times\cdots\times I_d$ has relative size at least
\[
        (1-N^{-2})^d N^{-9000}\ge \tfrac12 N^{-9000}\ge \xi .
\]
Thus Algorithm~\ref{alg2} lists a word in this rectangle. Its radii
preserve (i) and (ii) by the first-split count above.
Each nonempty child can choose a good seed from the full list of walk endpoints.
These walks need not be the ones used to choose the radii.
Induction extends the trace with the stated bounds by the proof
of Lemma~\ref{lem34}.
\end{proof}

\newpage
\subsection{Approximation Guarantee and Running Time}\label{sec35}

For $k>\log(1/\varepsilon)$, both the algorithm of Theorem~\ref{thm11} and the sampling
variant used in Appendix~\ref{appE} minimize $T[a,t]$ over $a\le k$ and $t\le m$.
The option of covering $V$ with a single ball guarantees that the minimum is
finite. Lemma~\ref{lem31} then gives a feasible solution whose cost is at most
the selected value.

\paragraph{Cost of the dynamic program.}
For each partition, we enumerate the union $H\cup\mathcal C$ and specify which of its balls
are inherited. Since the sets are disjoint and $|\mathcal B|\le n^2$, the number of pairs
$(H,\mathcal C)$ is at most
\[
 \sum_{j=0}^W 2^j\binom{n^2}{j}
 \le n^{2W}\sum_{j\ge 0}\frac{2^j}{j!}=e^2n^{2W}.
\]
Each table has at most $(k+1)(n+1)$ entries. For a fixed pair, we minimize each child entry
over the available copies and combine the child tables using~\eqref{eq2}. Each merge takes
$O(k^2n^2)$ additions and comparisons. We skip infinite entries and discard any partial
allocation that exceeds $k-|H|-|\mathcal C|$ openings, since no later subregion can reduce
this number. When combining component tables, we cap the total number of openings at $k$.

For both generators, every scale is $2nr/2^j$ with $j=O(\log(n/\varepsilon))$.
Thus scales, grid radii and expanded radii have linear encoding length.
Each finite entry is a sum of at most $k$ opening costs and has polynomial encoding
length, as do the table indices by the size bounds for both generators.
Comparisons with powers of two suffice for the logarithmic thresholds.
The convention of Section~\ref{sec2} absorbs the overhead of exact arithmetic and indexing.

\paragraph{Deterministic guarantee.}
For the correct guess $r=r_{\max}$, Lemma~\ref{lemDtrace} supplies a trace in
every component. By Lemma~\ref{lem32}, the selected value is at most
$(1+\varepsilon)\OPT_m$. Both budgets hold without rounding.

By Lemma~\ref{lemDsize}, we can generate all copies and partition lists over all guesses
in $(n/\varepsilon)^{O(1)}$ time with fixed tie breaking. We compute the tables from the
leaves up. For each partition and each of the at most $e^2 n^{2W}$ pairs
$(H,\mathcal C)$, looking up child copies, minimizing over seeds and merging
by~\eqref{eq2} take polynomial time in $n$. The running time is
\[
           (n/\varepsilon)^{O(1)} n^{2W}=n^{O(\log(1/\varepsilon))}.
\]

\paragraph{Randomized variant.}
For any $0<\delta<1/2$, with probability at least $1-\delta$ the sampler of
Section~\ref{sec34} gives all components admissible traces for the correct guess. Lemmas~\ref{lem33} and~\ref{lem34} give $K=21$ and
$W=294+\lceil\log(8/\varepsilon)\rceil$, so Lemma~\ref{lem32} yields the same approximation guarantee.

There are at most $n^2$ guesses for $r_{\max}$. With $s=\lceil\log(n/\delta)\rceil$
copies per component root, Lemma~\ref{lem38} bounds the number of copies and attempts
per guess by $O(s n^{270}\varepsilon^{-30})$. Each attempt considers at most $n$ pivots.
Finding a pivot takes $O(n^2)$ time by checking all pairs of remaining points,
and scanning the grid takes $O(J)=O(n)$ trials per pivot. Since $J$ is a power of two,
each draw uses at most $\log J$ fair bits. In a scan, we accept the current index if
a fresh uniform draw from $\{0,\ldots,J-1\}$ is below $9q$.

For each fixed pair $(H,\mathcal C)$, we scan each child copy once and perform at most
one merge per child. Since every child has at least one copy and each nonroot copy is
generated by exactly one attempt, the total work per guess is bounded by the number of copies and attempts
times $O(n^{2W+4})$. This includes testing candidate
sets, initializing tables, and recording and recovering the solution. The preliminary
halvings take $O(\log(n/\varepsilon))=O(n)$ steps per copy since
$\log(1/\varepsilon)<k\le n$.

Summing over all guesses gives a running time of $O(s n^{2W+276}\varepsilon^{-30})$.
Since $W=O(\log(1/\varepsilon))$ and $\varepsilon^{-30}\le n^{30\log(1/\varepsilon)}$
for $n\ge2$, this is $s n^{O(\log(1/\varepsilon))}$. As $s$ is at most linear in the
input length, both variants run in $n^{O(\log(1/\varepsilon))}$ time.

If $n-m\le k$, we cover any $n-m$ points with balls of radius zero.
For $k\le\log(1/\varepsilon)$, exact enumeration takes $n^{O(k)}$ time.
Combining the cases gives a running time of $n^{O(\min\{k,\log(1/\varepsilon)\})}$.

Euclidean distances can be irrational even when all coordinates are rational.
Appendix~\ref{appB} extends Theorem~\ref{thm11} to this setting with the same running time.

\section{A Matching Running Time Lower Bound}\label{sec4}

We prove both parts of Theorem~\ref{thm12} by a deterministic reduction
that preserves an additive gap of one even on metrics arbitrarily close
to trees. We first prove the lower bounds for fixed parameters and then
derive the uniform bounds.

\subsection{The Orthogonal Vectors Hypothesis}\label{sec41}

In the \emph{$\ell$-Orthogonal Vectors} problem ($\ell$-OV), we are given $\ell$ lists
$L_1,\ldots,L_\ell$, each containing $M$ Boolean vectors of dimension $D$. The goal is to
decide whether there exist vectors $v_i\in L_i$, one from each list, such that
\[
  \sum_{j=1}^{D}\prod_{i=1}^{\ell} v_i[j]=0.
\]
Equivalently, for every coordinate $j\in[D]$, at least one selected vector has a zero
in coordinate $j$. We distinguish the number $\ell$ of lists from the number $k$ of
balls available in the MSR instance.

We use two versions of the $k$-Orthogonal Vectors Hypothesis. For every fixed
integer $\ell\ge2$ and constant $\eta>0$, the deterministic version rules out
a deterministic algorithm for $\ell$-OV running in $O(M^{\ell-\eta}\poly(D))$
time uniformly over all $D=\omega(\log M)$. The randomized
version~\cite[Hypothesis~4]{VW19} excludes randomized algorithms with the
same time bound and error at most $1/3$.

\subsection{A Reduction to MSR}\label{sec42}

We first consider MSR with $\ell$ balls and no outliers. We adapt Gadekar's
use of auxiliary points and geometrically increasing radii~\cite{Gad26} to
force a low-cost cover to select exactly one vector from each list.
We encode each vector entry by adding the corresponding bit to the
projected tree distance between the vector and the coordinate. Fix an integer $R\ge1$ and put
\[
  w_i=R2^{i-1}\quad(i\in[\ell]),\qquad
  S=\sum_{i=1}^{\ell} w_i=R(2^\ell-1).
\]
A ball of radius $w_i$ centered at a vector in list $i$ covers precisely the coordinates
where that vector is zero. Thus, one such ball per list covers all coordinates exactly
when the selected vectors form an orthogonal tuple.

To realize this correspondence, create a set $X=\{x_1,\ldots,x_D\}$ of coordinate points. For each list
$L_i=(v_{i,1},\ldots,v_{i,M})$, create a set $P_i=\{p_{i,1},\ldots,p_{i,M}\}$ of
candidate centers, where $p_{i,s}$ represents $v_{i,s}$, and a set $A_i$ of
$\ell+1$ auxiliary points. All points are
distinct, even those representing identical vectors. Every point of
$V_0=X\cup\bigcup_{i=1}^{\ell}(P_i\cup A_i)$ may serve as a center.

In a weighted tree $T_0$ with root $o$, join $o$ to a vertex $u_i$ for each
$i\in[\ell]$ and attach each point of $A_i$ to $u_i$. Give all these edges for
list $i$ length $w_i$. Map each point of $X$ to $o$, each point of $P_i$ to $u_i$,
and each auxiliary point to itself. Denote this map by $\pi$ and write
$d_0(x,y)=d_{T_0}(\pi(x),\pi(y))$. The internal vertices $o,u_1,\ldots,u_\ell$
do not belong to $V_0$.

Set $d(x,x)=0$ and, for distinct points, set $d(x,y)=\max\{1,d_0(x,y)\}$ except
for the pairs
\begin{equation}\label{eqov}
  d(x_j,p_{i,s})=d(p_{i,s},x_j)=w_i+v_{i,s}[j].
\end{equation}
In particular, $B(p_{i,s},w_i)$ covers $P_i\cup A_i$ and exactly those $x_j$
for which $v_{i,s}[j]=0$.

We next verify that $d$ is a metric. Since $d\ge d_0$, the triangle inequality for
any pair $x,y$ with $d(x,y)=d_0(x,y)$ follows from that of the tree. Distinct points with the same image
have distance one, the minimum positive distance. It remains to consider
$d(x_j,p_{i,s})=w_i+1$. Removing the edge $ou_i$ separates the two images.
For any third point $y$ distinct from both endpoints, one of the two paths
from $o$ to $\pi(y)$ and from $\pi(y)$ to $u_i$ uses this edge. The corresponding
distance is at least $w_i$ and the other is at least one, as required.

\begin{lemma}\label{lem41}
For $V_0$ with at most $\ell$ balls and no outliers, the optimum is $S$ on a
yes-instance of $\ell$-OV and $S+1$ on a no-instance. Every cover of $V_0$ by at
most $\ell$ balls of total cost below $S+1$ contains exactly one ball $B_i$ centered
in each $P_i$, with $w_i\le r_{B_i}<w_i+1$. The corresponding vectors form an
orthogonal tuple.
\end{lemma}

\begin{proof}
Given an orthogonal tuple, open a ball of radius $w_i$ at the selected center
in each $P_i$. These balls cover $V_0$ at cost $S$ by~\eqref{eqov}. For an
arbitrary tuple, increasing any one radius by one suffices to cover all of $X$,
so the optimum is always at most $S+1$.

Conversely, let $\mathcal F$ cover $V_0$ with at most $\ell$ balls of total cost below
$S+1$. For $i=\ell,\ldots,1$, we show by descending induction that $\mathcal F$ contains
a ball $B_i$ centered in $P_i$ with radius at least $w_i$. Let $\mathcal G_i=\{B_j:j>i\}$
be the balls already identified. Since the radii $w_j$ grow geometrically,
reserving $w_j$ for each $j>i$ leaves a budget of less than $2w_i$. Indeed,
\[
 \cost(\mathcal F)-\sum_{j>i}w_j
 =\sum_{j>i}(r_{B_j}-w_j)+\sum_{B\in\mathcal F\setminus\mathcal G_i}r_B
 <1+\sum_{j=1}^i w_j=2w_i-R+1\le 2w_i.
\]
Each excess $r_{B_j}-w_j$ is nonnegative by induction.

Since $|A_i|=\ell+1$, some $a\in A_i$ is not a center. For $j>i$, covering $a$ with
$B_j$ would require $r_{B_j}-w_j\ge2w_i$. Any remaining ball centered outside $P_i$
would need radius at least $2w_i$ to cover $a$. Both possibilities exceed the remaining budget.
Thus a new ball $B_i$ centered in $P_i$ covers $a$ and has radius at least $w_i$.

These $\ell$ balls exhaust $\mathcal F$. Their radii sum to at least $S$ and their total
excess is less than one, so $w_i\le r_{B_i}<w_i+1$ for every $i$. By~\eqref{eqov},
$B_i$ covers exactly the coordinates where its vector is zero. Since all coordinates
are covered, the selected vectors form an orthogonal tuple.
\end{proof}

\paragraph{Additional balls and outliers.}
For $k\ge\ell$ and $m\ge0$, we preserve the gap by adding a set $Z$ of $k-\ell+m$ points. Attach each
$z\in Z$ to $o$ by an edge of length $S+1$ and set $\pi(z)=z$. Keep $d$ on $V_0$
and use the projected tree distance for every pair involving $Z$. The same
triangle inequality argument applies to $V=V_0\cup Z$.

\newpage
\begin{lemma}\label{lem42}
The optimum on $V$ with at most $k$ balls and outlier budget $m$ equals the
optimum on $V_0$ with at most $\ell$ balls and no outliers. Every feasible cover
of $V$ of cost less than $S+1$ has exactly one center in each $P_i$, and these
centers identify an orthogonal tuple.
\end{lemma}

\begin{proof}
Extend an optimal cover of $V_0$ by covering $k-\ell$ points of $Z$ with
zero-radius balls and leaving the other $m$ points uncovered.

For the reverse inequality it suffices to consider a feasible cover of cost
below $S+1$, since the old optimum is at most $S+1$. Add a zero-radius ball
at each uncovered point, bringing the number of balls to at most $k+m$.
Each point of $Z$ is at distance at least $S+1$ from every other point.
Thus any ball covering it is centered there and covers nothing else.
Deleting all balls centered in $Z$ leaves a cover of $V_0$ with at most
$k+m-|Z|=\ell$ balls and no greater cost.

By Lemma~\ref{lem41} the remaining balls identify an orthogonal tuple.
All $\ell$ have positive radius, so none was added to cover an omitted point.
Their centers already occur in the original cover.
\end{proof}

\subsection{Proof of Theorem~\ref{thm12}}\label{sec43}

The gap in Lemma~\ref{lem42} allows us to solve $\ell$-OV using a
$(1+\varepsilon)$-approximation for MSR whenever $\varepsilon S<1$.

\paragraph{A lower bound for fixed parameters.}
Fix integers $k\ge\ell\ge3$, $m\ge0$, and $R\ge1$, and a rational
$0<\varepsilon\le1/2$ such that
\begin{equation}\label{eqgap}
  \varepsilon R(2^\ell-1)<1.
\end{equation}
Under the deterministic hypothesis of Section~\ref{sec41}, no deterministic
algorithm achieves a $(1+\varepsilon)$-approximation in total time $O(n^{\ell-\eta})$
for any constant $\eta>0$. Under the randomized
hypothesis, the same bound holds for randomized algorithms with success
probability at least $7/8$. Both bounds hold even on integer metrics with
distances at most $4w_\ell$.

Suppose such an MSR algorithm exists. Run it on the instance of
Section~\ref{sec42}. Accept if and only if the returned centers include
exactly one point of each $P_i$ and the corresponding vectors form an
orthogonal tuple. On a yes-instance, Lemmas~\ref{lem41} and~\ref{lem42}
give $\OPT_m=S$. Every successful run returns a feasible cover of cost at
most $(1+\varepsilon)S<S+1$ by~\eqref{eqgap}, so Lemma~\ref{lem42}
guarantees acceptance. On a no-instance, no tuple passes the test.
Construction and verification are deterministic. With a deterministic
MSR algorithm, this test always decides $\ell$-OV correctly. With a randomized
one, it accepts each yes-instance with probability at least $7/8$, so the
error is one-sided and at most $1/8$.
To bound the running time, observe that the constructed instance has
\[
  n=\ell M+D+\ell(\ell+1)+k-\ell+m=O_{k,m}(M+D)
\]
points. Every projected point is within $2w_\ell$ of $o$, since
$S+1=2w_\ell-R+1\le2w_\ell$. The distances in~\eqref{eqov} are at most
$w_\ell+1$, so every distance is an integer at most $4w_\ell$. We can write
the full matrix directly from the point types, list indices, and vector
entries in total time $O_{k,m,R}(n^2\log^{O(1)}n)$. Verification takes
one scan of the output and $O(\ell D)$ coordinate tests.

Put $\eta'=\min\{\eta,1/2\}$. Since $\ell\ge3$, the total time, including
construction and verification, is
\[
  O_{k,m,R,\varepsilon,\eta}\bigl((M+D)^{\ell-\eta'}\bigr)
  \subseteq O_{k,m,R,\varepsilon,\eta}\bigl(M^{\ell-\eta'}D^\ell\bigr),
\]
using $M+D\le2MD$. For fixed $\ell$, this contradicts the corresponding
hypothesis in Section~\ref{sec41}.

\paragraph{The uniform lower bound.}
Fix any $m\ge0$. Suppose a deterministic algorithm, or a randomized
algorithm with success probability at least $7/8$, achieves a
$(1+\varepsilon)$-approximation in time $f(k,\varepsilon)n^{g(k,\varepsilon)}$
times a polynomial of absolute degree $c$ in the input length, where $f$ is
computable and $g(k,\varepsilon)=o(\min\{k,\log(1/\varepsilon)\})$ uniformly
over $k$ and $\varepsilon$ as $\min\{k,\log(1/\varepsilon)\}\to\infty$.

With $R=1$ and $\ell=k$, the two possible optimum values are $2^k-1$ and $2^k$.
Taking $\varepsilon=2^{-k}$ gives $\varepsilon S=1-2^{-k}<1$ as required by~\eqref{eqgap}
and makes both terms in
$\min\{k,\log(1/\varepsilon)\}$ equal to $k$. For fixed $k$, the input length
is $O_{k,m}(n^2)$ on our instances, so the polynomial factor contributes at most
$O_{k,m}(n^{2c})$. Since $g(k,2^{-k})=o(k)$, we can choose a sufficiently large
fixed $k$ such that $g(k,2^{-k})+2c\le k-1$. For this choice of $k$, the prefactor
$f(k,2^{-k})$ is constant. The resulting $O_{k,m}(n^{k-1})$ bound contradicts the fixed-parameter
lower bound above. Since $m$ was arbitrary, this proves Theorem~\ref{thm12}.

\subsection{Hardness in Metrics Close to Trees}\label{sec44}

Increasing $R$ preserves the additive gap of one while making the unit changes
in~\eqref{eqov} small relative to the tree distances. We give the algorithm
the tree in addition to the distance matrix. The objective still uses $d$,
and centers must belong to $V$.

\begin{lemma}\label{lem43}
The metric $(V,d)$ of Section~\ref{sec42} admits a weighted tree $T$ of depth
two with leaf set $V$ and $n+\ell+1$ vertices such that
$d(x,y)\le d_T(x,y)\le(1+1/R)d(x,y)$ for all $x,y\in V$.
\end{lemma}

\begin{proof}
Start with the projected tree including $Z$. Attach each $x_j$ to $o$ and
each $p_{i,s}$ to $u_i$ by a separate edge of length $1/2$. The only internal
vertices are $o,u_1,\ldots,u_\ell$. Distinct points with the same projection
have distance one in both metrics. For distinct projections, the projected
distance is at least $R$ and the new edges add at most one. In particular,
$d_T(x_j,p_{i,s})=w_i+1\ge w_i+v_{i,s}[j]$. For every other pair with distinct
projections, $d$ equals the projected distance. Hence for distinct projections
we have $d\le d_T\le d+1\le(1+1/R)d$.
\end{proof}

\begin{corollary}\label{cor44}
For every fixed $\gamma>0$ and every fixed integer $m\ge0$, both lower
bounds in Theorem~\ref{thm12} hold under their respective hypotheses even
when the algorithm is given a weighted tree of depth two with leaf set $V$
satisfying $d\le d_T\le(1+\gamma)d$ on $V$.
\end{corollary}

\begin{proof}
Set $R=\lceil1/\gamma\rceil$, $\ell=k$, and $\varepsilon=1/(R2^k)$.
Lemma~\ref{lem43} supplies the tree, which we can write in total time
$O_{k,R}(n\log n)$. We still have $\varepsilon S=1-2^{-k}<1$
and $\min\{k,\log(1/\varepsilon)\}=k$. The argument of Section~\ref{sec43}
therefore applies with this fixed $R$.
\end{proof}

\paragraph{A fixed outlier fraction.}
Both Theorem~\ref{thm12} and Corollary~\ref{cor44} extend to $m=\lfloor\beta n\rfloor$
for every fixed rational $0<\beta<1$. Put $N=|V_0|+k-\ell$, choose
$n=\lfloor N/(1-\beta)\rfloor$, and add $k-\ell+m$ points as in
Lemma~\ref{lem42}. Indeed, $N-1<(1-\beta)n\le N$, so
$n-\lfloor\beta n\rfloor=\lceil(1-\beta)n\rceil=N$ and the resulting
instance has exactly $n$ points. Since $n=O_\beta(N)$, the construction
time and input size bounds of Section~\ref{sec43} still hold with constants
depending on $\beta$ in place of $m$.

\paragraph{Exact optimization.}
The reduction of Section~\ref{sec42} also shows that exact MSR is NP-hard for every fixed $\gamma>0$
and $m\ge0$, even with the tree in Corollary~\ref{cor44}. Given a CNF formula with $\ell$
variables, create one list per variable with one vector for each of its two
truth values. Use one coordinate per clause and set the corresponding entry
to zero exactly when that truth value satisfies a literal of the clause.
An orthogonal tuple exists exactly when the formula is satisfiable.
Taking $k=\ell$ and $R=\lceil1/\gamma\rceil$, Lemmas~\ref{lem41}
and~\ref{lem42} give optimum $S$ in the satisfiable case and $S+1$ otherwise.
The matrix and tree have polynomial size since each distance and edge length
uses $O(\ell+\log(2R))$ bits.

\section{A 2-Approximation for MSD with Outliers}\label{sec5}

Applying Theorem~\ref{thm11} with accuracy $\varepsilon/2$ gives a $(2+\varepsilon)$-approximation
for MSD with outliers. Indeed, a cluster of diameter $d$ fits in a ball of radius $d$ centered
at any of its points, and the points assigned to a ball of radius $r$ have diameter at most
$2r$. To obtain the factor of $2$ in Theorem~\ref{thm13}, it suffices to find a feasible ball
cover of cost at most $\OPT_m^{\mathrm{diam}}$.

In Section~\ref{sec3}, we enlarge shared balls to limit how many a region inherits and stop
the recursion at scale $u$ to limit the number of scales. Both steps can increase the cost
of the cover (Lemma~\ref{lem32}). For MSD, the structure of an optimal clustering lets us
bound the number of shared balls without enlarging them. To remove the global stopping scale, we run the deterministic generator
in segments and reuse subproblems at their boundaries.

\subsection{Adapting the Dynamic Program to MSD}\label{sec51}

Among optimal clusterings covering exactly $n-m$ points, fix one
$\mathcal C^\star$ with the fewest clusters. Such an optimum exists since we may
discard excess points and empty clusters. For each $C\in\mathcal C^\star$, choose $c_C,y_C\in C$
at distance $d_C=\diam(C)$, taking $c_C=y_C$ for a singleton. The ball $B_C=B(c_C,d_C)$
covers $C$ and belongs to the set $\mathcal B$ of at most $n^2$ candidate balls from
Section~\ref{sec2}. Since the clusters are disjoint, the chosen centers $c_C$ are distinct.

A partition may split $B_C$ without splitting $C$, since the ball may contain points outside
the cluster. As long as $C$ remains intact, we can leave its coverage to the unique child
containing it, even if $B_C$ extends beyond that child. In the analysis, we therefore
open $B_C$ for sharing only when $C$ is first split. We then pass $B_C$ only to children
containing a point of $C$.

To allow these choices without knowing $\mathcal C^\star$, we change the inheritance rule
of Section~\ref{sec32}. Let $H$ be the balls inherited by a region $S$ and $\mathcal F$ the
new balls opened for sharing when we subdivide $S$. For each child $U$, the dynamic program
tries every subset $H_U\subseteq H\cup\mathcal F$.

We first describe the computation on a recursion tree. A node may offer several partitions,
with one or more copies of each child for a given partition. Section~\ref{sec53} shows how to reuse subproblems
across these choices. The root represents $(V,z,\diam(V))$ for an arbitrary $z\in V$ and
inherits no balls. A subdivision at scale $D$ produces children of scale $D/2$ and at most
one residual child of scale $D$. We omit the preliminary halvings of Section~\ref{sec31}
and impose no minimum scale. A sole child may retain all of $S$, even at
the same scale when its auxiliary set shrinks (Section~\ref{sec53}).

We allow at most $K=21$ newly shared balls and at most $W_{\mathrm{diam}}=296$ inherited
and newly shared balls in total. Sections~\ref{sec52} and~\ref{sec54} justify both bounds. At a node $v$
representing $(S,z,D)$, we keep a table for each inherited set $H$ with
$|H|\le\min\{k,W_{\mathrm{diam}}\}$.

As in Section~\ref{sec32}, $T_{v,H}[a,t]$ minimizes additional cost over the choices available
at $v$ with $a$ new openings and $t$ points reported as uncovered. Count all new openings,
including those of radius zero, before deduplication. We require
$0\le a\le k-|H|$ and $0\le t\le |S|$.

For each partition, we enumerate $\mathcal F\subseteq\mathcal B\setminus H$ satisfying
\[
  |\mathcal F|\le K,\qquad |H|+|\mathcal F|\le\min\{k,W_{\mathrm{diam}}\}.
\]
Thus every allowed $H_U$ has a table. If $|H|=W_{\mathrm{diam}}$, we can still subdivide
with $\mathcal F=\emptyset$. We allow balls in $\mathcal F$ to extend outside $S$,
since $C\subseteq S$ need not imply $B_C\subseteq S$.

At any node we may stop without opening a ball and report the
$t_H=|S\setminus\bigcup_{B\in H} B|$ remaining points as uncovered, giving $T_{v,H}[0,t_H]=0$.
If $|H|<k$, we may instead cover $S$ with $B(z,D)$ at cost $D$, or with a ball of radius
zero for a singleton. This initializes $T_{v,H}[1,0]$ even if the terminal ball lies outside
$\mathcal B$. All other entries are initially $+\infty$.

For each partition and each choice of $\mathcal F$, we minimize entrywise over the available copies
and inherited sets $H_U$ of each child. We combine the child tables by~\eqref{eq2},
reserving $|\mathcal F|$ openings and charging each ball in $\mathcal F$ once at its original
radius. Every ball passed to a child belongs to $H$ or is paid for at $v$, and different
children report points in disjoint regions. Thus the induction in Lemma~\ref{lem31} applies
with each $A^+$ replaced by $A$. From any finite entry we can recover at most $a$ balls of
cost at most $T_{v,H}[a,t]$ that, together with $H$, cover all but at most $t$ points of $S$.

To bound the cost at the root, we trace $\mathcal C^\star$ through the recursion.
Initially, all clusters in $\mathcal C^\star$ are \emph{pending}. A pending cluster $C$
stays in the unique child containing it until it is first split. At that subdivision we
open $B_C$ at cost $d_C$. At this and every subsequent subdivision we pass $B_C$ to
each child containing a point of $C$.

Under this rule, the point set $S$ alone determines which clusters are pending and which
are inherited. The regions on the path to $S$ are nested, so a cluster meeting $S$ was
split earlier exactly when it has a point outside $S$. Thus the pending clusters are
those contained in $S$, and the \emph{inherited clusters} are those meeting both $S$ and
$V\setminus S$.

Let $\mathcal A_S$ be the family of pending clusters. If $\mathcal A_S$ is empty, we stop
without opening a ball. Otherwise, we cover $S$ with one ball if $S$ is a singleton or if
$\sum_{C\in\mathcal A_S}d_C\ge D$. In all other cases $S$ \emph{requires subdivision}.
We then choose an available partition and one available copy of each child and recurse on
these copies. The resulting choices form a \emph{trace} of $\mathcal C^\star$. A \emph{prefix}
records only the choices made so far, without assuming that the trace can be completed.

\begin{lemma}\label{lem51}
Suppose there is a trace of $\mathcal C^\star$ in which each subdivision splits at most $K$
pending clusters and the number of inherited clusters plus the number newly split is at most
$W_{\mathrm{diam}}$. Then the table at the root $v_0$ contains an entry satisfying
\[
  a\le k,\qquad t\le m,\qquad T_{v_0,\emptyset}[a,t]\le\OPT_m^{\mathrm{diam}}.
\]
\end{lemma}

\begin{proof}
Charge the opening of $B_C$ at the first split of $C$ to $C$ itself. At a terminal region,
charge any ball opened there to all its pending clusters. By the stopping rule, their
diameters sum to at least the cost of that ball. Each opening thus accounts for at least
one cluster, and no cluster is charged twice. We open at most $|\mathcal C^\star|\le k$
balls of total cost at most $\sum_{C\in\mathcal C^\star}d_C=\OPT_m^{\mathrm{diam}}$.

Consider a point $x\in C$ for some $C\in\mathcal C^\star$. If its terminal region opens a
ball, that ball covers $x$. Otherwise the region has no pending clusters, so $C$ was split
earlier. The region then inherits $B_C$ and does not report $x$ as uncovered. Hence only
the $m$ points outside the optimal clustering can be reported as uncovered.

It remains to verify that the dynamic program can realize the trace. The balls $B_C$ are
distinct members of $\mathcal B$, and the joint bound at each subdivision also bounds the
inherited set of every child, including terminal children. Within any region, the clusters
charged for new openings are distinct from its inherited clusters, so $a+|H|\le k$ for
every required entry. The dynamic program therefore considers every choice on the trace.
Minimizing at each entry preserves both indices and cannot increase the cost.
\end{proof}

\subsection{Bounding the Number of Shared Clusters}\label{sec52}

Lemma~\ref{lem51} requires two bounds at each subdivision, one on the number of newly split
clusters and one on the total number of inherited and newly split clusters. Every cluster
inherited by a region $(S,z,D)$ meets $S$. We call such a cluster \emph{large} if $d_C>D$
and \emph{small} otherwise.

\paragraph{Large shared clusters.}
For MSR, we enlarged shared balls to bound their radii relative to $D$. For MSD, optimality
alone limits the number of large clusters that a region can inherit.

Suppose that $S$ inherits four large clusters $C_1,\ldots,C_4$, with diameters $d_1\ge d_2\ge
d_3\ge d_4>D$. Choose $x_i\in C_i\cap S$ for each $i$. Since $S\subseteq B(z,D)$, the distance
between any two of these points is at most $2D$. For $u\in C_i$ and $v\in C_j$ with $i\ne j$,
the triangle inequality along $u,x_i,x_j,v$ gives $d(u,v)\le d_i+2D+d_j$. Hence,
\[
  \diam\left(\bigcup_{i=1}^4 C_i\right)\le d_1+d_2+2D<\sum_{i=1}^4 d_i.
\]
Merging the four clusters would preserve the set of covered points and decrease the total
diameter, contradicting the optimality of $\mathcal C^\star$. Thus, $S$ inherits at most three
large clusters.

\paragraph{Small shared clusters.}
When the cluster diameters are small compared with $D$, the term $2D$ can exceed their sum. As
in Section~\ref{sec33}, we use a bound on first splits per scale along each path, together with
a protection rule, to limit how many small clusters a region can inherit.

Set $\alpha=3\cdot2^{-12}$. At the start of a subdivision of scale $D$,
call an inherited cluster $A$ \emph{tiny} if $d_A\le D/4096$.
It \emph{protects} $C$ if every point of $C$ is within distance $\alpha D$
of some point of $A$. A pending cluster protected by at least $K$ distinct
tiny clusters is \emph{forbidden}. The forbidden set stays fixed throughout
the subdivision. We use the following properties only in the analysis.

\begin{lemma}\label{lem52}
Suppose a prefix follows the stopping rule of Section~\ref{sec51} and satisfies
\begin{enumerate}[label=(\roman*),nosep,leftmargin=*]
\item along each path at most $K$ clusters are first split at any one scale,
\item no subdivision splits a forbidden cluster.
\end{enumerate}
At any region reached by the prefix, at most three inherited clusters are large.
The number of small inherited clusters plus the number newly split there
is at most $14K-1=293$, taking the latter number as zero before subdivision.
\end{lemma}

\begin{proof}
The bound for large clusters was proved above.
Fix a region $(S',z',D')$ reached by the prefix. Group its small inherited clusters by the
scale at which they were first split. If the prefix includes a subdivision of $S'$, include
all clusters newly split there in the group at scale $D'$. Each such cluster has diameter
less than $D'$ by the stopping rule. Every cluster under consideration meets $S'$.

Let $C$ belong to a group at scale $D\ge2^{12}D'$. Any cluster $A$ from a strictly larger
scale was already inherited at the subdivision that split $C$, since $A$ meets $S'$.
It was tiny there since $d_A\le D'\le D/4096$. Choose $x\in C\cap S'$ and $y\in A\cap S'$.
Every $v\in C$ satisfies $d(v,y)\le d(v,x)+d(x,y)\le d_C+2D'\le3D'\le\alpha D$.
Thus every such $A$ protected $C$.

As in Lemma~\ref{lem34}, choose the smallest scale $D\ge2^{12}D'$ with a nonempty group,
if any. This group contains at most $K$ clusters. All larger scales together contribute
at most $K-1$, since otherwise every cluster in the chosen group would have been forbidden
at its first split. The remaining $12$ scales contribute at most $12K$. This gives at most
$(K-1)+K+12K=293$ small clusters by (i) and (ii). Adding the three possible
large clusters gives $W_{\mathrm{diam}}=296$.
\end{proof}

In particular we can bound the number of tiny clusters \emph{before}
choosing any radius at the next subdivision.

\subsection{Reusing Subproblems Across Scales}\label{sec53}

The generator of Section~\ref{secDet} runs for only a short segment of
scales at a time. Many paths can reach the same center and scale with
different point sets. We shift the grid so that no pivot test made before a segment
can separate two points in the same part at its end.
This limits the number of distinct subproblems at which we restart.

\paragraph{Separating the grid from the distances.}
Let $J$ be the least power of two at least $\max\{4096,256n\}$ and put
$P=2n^2$. At each scale $D$ use one shift $\eta_D\in\{0,1/P,\ldots,(P-1)/P\}$
for all pivots and copies. The partition radii are
\[
 R_{D,j}=D\left(\frac1{64}+\frac{j+\eta_D}{J}\right),
 \qquad 0\le j<31J/64.
\]
Choose the least shift for which every $R_{D,j}$ is at distance greater than
$\delta_D=D/(4JP)$ from every input distance. Across all indices and shifts,
consecutive values are spaced $D/(JP)$ apart. Each distance thus rules out
at most one shift, and there are at most $n^2<P$ distances. This search uses
polynomially many rational comparisons. Only partition radii are shifted.

By the reverse triangle inequality, no such pivot ball separates two
points at distance at most $\delta_D$. Indeed, if one point were inside
and the other outside, the radius would be within $\delta_D$ of the distance
from the pivot to the inner point.

\paragraph{One segment.}
We start at $(V,z,\diam(V))$ for an arbitrary $z\in V$. A segment starting at
scale $D_0$ ends when we first reach $u=D_0/2^\ell$, where
$\ell=\lceil\log(8JP)\rceil$. Only halvings count toward this limit.
At each entrance $(S,z,D_0)$ we keep $S$ and the inherited balls, reset
the auxiliary set to $E_0=B(z,D_0)$ and try every root seed in $\Omega$.
A child reaching $u$ refers to the next segment's table. Crossing the
boundary neither opens a ball nor reports a point.

All entrances with the same $(z,D_0)$ share one \emph{template}. We run
the generator of Section~\ref{secDet} on the full set $E_0$ down to scale $u$,
shifting the grid but keeping the index maps, walks and hitting sets. For each auxiliary set
$E$ we take $\nu=6$ and round $\max\{2,|E|/M_6\}$ up to a power of two $B$,
where $M_i=\max_{x\in E}|E\cap B(x,D/2^i)|$. We fix ties in advance.

Starting with $U=E$, we choose a pivot $x\in U$ maximizing $|U\cap B(x,D/64)|$,
record $U\cap B(x,D/2)$ as its auxiliary child and delete $U\cap B(x,D/64)$
from $U$. For $B\le8$ we stop after one pivot. Otherwise we repeat until $U$
is empty or its maximum local density falls below $M_6/B$. Any remaining
$U$ becomes the auxiliary residual child.

In each partition a point goes to the first ball containing it or, if all
tests fail, to the residual part. Each part lies in its auxiliary child
since all radii lie in $[D/64,D/2)$. A pivot child uses center $x$ and scale
$D/2$. The residual child keeps the current center and scale, even at the
starting scale. Children within the segment take their seeds from the walk
endpoints. At $u$ the next segment offers all root seeds.
\hyperref[secImpl]{Appendix~\ref*{appE}} gives optional shortcuts for seeds and table merges.

To use the template at $S$, we intersect each part with $S$. For ordered
pivot balls $A_1,\ldots,A_d$ the branch sets are $A_i\setminus\bigcup_{j<i} A_j$
and $V\setminus\bigcup_j A_j$. These restrictions commute with intersection
with $S$ because the pivots and available choices are independent of $S$.
We omit empty parts, keep a sole child even if it retains the entire actual
set, and stop at singletons. The terminal options of Section~\ref{sec51} apply
everywhere. For a singleton reaching $u$, they apply at the next segment's
root with the inherited set chosen for that child.

\begin{lemma}\label{lem53}
Let $T$ be the part at scale $u$ along any path of the full template
for $(z,D_0)$. For every entrance $(S,z,D_0)$ reachable from the root,
either $S\cap T=\emptyset$ or $S\cap T=T$.
\end{lemma}
\begin{proof}
The set $T$ consists of the points of $E_0$ routed along this path.
It can be smaller than the auxiliary set there. It lies in a ball of
radius $u$, so for nonempty $T$ we have
\[
 \diam(T)\le 2u\le\frac{D_0}{4JP}=\delta_{D_0}.
\]
Every pivot test on the path to the entrance has scale $D\ge D_0$,
hence is constant on $T$ since $\delta_D\ge\delta_{D_0}$.
Each earlier branch requires zero or more tests to fail and possibly
one to succeed. Its condition is therefore constant on $T$ as well.
Starting from $V$, these conditions alone determine $S$.
Resetting the auxiliary set adds no actual points, and passing balls
to a child removes none. Thus if one point of $T$ belongs to $S$, all do.
\end{proof}

\paragraph{Reusing tables.}
At each reachable entrance $(S,z,D_0)$ and for each allowed $H$, we store
the entrywise minimum over all root seeds, retaining both indices $a,t$.
A boundary child uses the table for its actual set, center, scale and
chosen inherited set. Within a segment we keep separate copies for each
partition.

This gives the same entries as making a fresh copy of the next segment
at each reference. Indeed, all continuations at a fixed entrance and $H$
have the same options regardless of the incoming path. For a fixed
partition, newly opened set $\mathcal F$ and allocation of both budgets,
each child independently chooses a copy and a subset of $H\cup\mathcal F$.
We can minimize separately for each child before applying~\eqref{eq2}.
Induction from the last segment proves equality with the unfolded tree.
To recover a cover, follow the stored minimizing choices. Two diverging
paths in a recovery enter disjoint parts and cannot revisit the same
nonempty entrance.

\begin{lemma}\label{lem54}
The templates and all required tables can be computed deterministically
in time polynomial in the input length.
\end{lemma}
\begin{proof}
Within a segment use the potential from Lemma~\ref{lemDsize} with the
local cutoff $u$,
\[
 \Gamma(E,D)=\frac{2D}{u}|E|\prod_{i=1}^6 M_i.
\]
At a root it is at most $2^{\ell+1}n^7=n^{O(1)}$. The auxiliary children
are unchanged by the shift. The potential ratio is at most $1/B$ for
each pivot child and at most $7/8$ or $1/B$ for the residual child
according as $B\le8$ or $B>8$. Count a boundary reference as a leaf
with its recorded auxiliary set, before the reset. The new root seeds
belong to the next template. There are therefore still at most $B^c$
child copies per node for an absolute $c$.
Thus the same constant power of $\Gamma$ as in Lemma~\ref{lemDsize}
bounds the size up to a constant factor, including residual steps.
Including all root seeds, let $A(n)=n^{O(1)}$ bound the size of one template.

Write $\Delta=\diam(V)/\min_{x\ne y}d(x,y)$. A nonempty auxiliary set is
a singleton once $2D$ is below the minimum positive distance, and each
residual step strictly shrinks the auxiliary set. We can therefore stop
generating at auxiliary singletons. There are $s=O(1+\log\Delta)$ possible
segment start scales, polynomial in the input length. For each such scale
there are at most $n$ centers. By Lemma~\ref{lem53}, every nonroot entrance
is a boundary part of one of these $sn$ templates, with its specified
center and scale. Hence there are at most $1+snA(n)$ distinct entrances.
For each entrance, restricting the template once suffices for all $H$,
even though individual parts inside the segment may shrink. Thus at most
$(1+snA(n))A(n)$ node occurrences suffice before tabulating inherited sets.

Starting at the root, enqueue each distinct $(S,z,D_0)$ only once,
representing $S$ by its $n$-bit incidence vector. Compute tables in
reverse segment order and from leaves to roots within a segment.
There are at most $n^2$
candidate balls and $K,W_{\mathrm{diam}}$ are constants. Thus each node
has polynomially many tables and choices of $\mathcal F$, and the child
minima and budget merges take polynomial time. For input length $b_{\rm in}$, we have
$\log\Delta=O(b_{\rm in})$, and scales and shifted radii use $O(b_{\rm in}+\log n)$ bits.
Each finite cost is a sum of at most $k$ input distances or terminal radii. Using the product
of their denominators gives an encoding of length $O(k(b_{\rm in}+\log n))$.
\end{proof}

\subsection{A Trace of the Optimal Clustering}\label{sec54}

To apply the radius choices to the shifted grid, we give each cluster
weight $q_C=d_C/2$. For any subfamily $\mathcal A$ of $\mathcal C^\star$
contained in a ball of radius $R$,
\[
 \sum_{C\in\mathcal A}q_C\le R,
 \qquad\text{with strict inequality if }|\mathcal A|\ge2.
\]
Indeed, the union has diameter at most $2R$. Merging would otherwise
improve the optimum or reduce the number of clusters at equal cost.
We use $q_C$ only as a weight. The ball opened for $C$ still has
radius $d_C$.

\begin{lemma}\label{lem55}
Lemma~\ref{lemLists} holds on the shifted grid with the comparison
balls replaced by optimal clusters of weight $q_C$. Light clusters have
$q_C<D/22$, and tiny clusters and protection are as in
Section~\ref{sec52}. Reach and cut are tested on the whole cluster.
\end{lemma}
\begin{proof}
We check the proof of Lemma~\ref{lemLists} and the two estimates in Appendix~\ref{appF}.
A pivot ball reaches $C$ if it meets $C$, and cuts it if it also
misses a point of $C$. The cut radii form a half-open interval of length at most $2q_C$,
containing at most $2Jq_C/D+1$ indices. All light clusters at minimum
distance below $D/2$ from the pivot lie in $B(x,13D/22)$, so their
weights sum to at most $13D/22$. The interval $[D/16,D/2)$ still
contains $7J/16$ indices. Thus Section~\ref{secCharge} gives the same
common threshold and $15$ groups separated by more than $10D/4096$.

All clusters protected by a given tiny cluster lie in its
$3D/4096$ neighborhood, of diameter at most $7D/4096$. They are light,
and all radii cutting any of them lie in one interval of length at most
$7D/4096$. Each tiny cluster affects at most one group, and
$293<15\cdot21$ gives a group affected by fewer than $21$ tiny clusters.
No radius in this group cuts a cluster protected by at least $21$ tiny clusters.

In the encoding of Lemma~\ref{lemLists}, send invalid indices to shifted index zero.
The short windows still lie below $3D/64$ since their numbers are at
most $2h-2$ and $\eta_D<1$.
With window length $L=J/(64h)$, use
\[
 a_{iC}=\frac JL\left(\min_{y\in C}d(x_i,y)/D-1/64-\eta_D/J\right)_+
\]
in Section~\ref{secLoss}. A cut in window $j$ implies
$j\ge\lfloor a_{iC}\rfloor$. If $B_i\ge a_{iC}$, the first radius of
window $B_i$ already reaches $C$. The threshold $\rho_i$ is at least
this radius, and every skipped window lies strictly below $\rho_i$,
also when $\rho_i\ge D/16$ is chosen from the groups. Hence retention
implies $B_i<a_{iC}$, and every cluster cut in a skipped window is
removed at this pivot. Since the entering weight is at most $D$,
we have $\sum_C(2Jq_C/D+1)/L\le129h$. The cut estimate in
Appendix~\ref{secLoss} and the count of skipped windows in Lemma~\ref{lemLists}
therefore give the same product bound before the tiny clusters are specified.
\end{proof}

\begin{lemma}\label{lem56}
The unfolded computation contains a trace of $\mathcal C^\star$
satisfying (i) and (ii) of Lemma~\ref{lem52}.
\end{lemma}
\begin{proof}
We choose good seeds separately in each segment. A boundary leaf
merely refers to a table, so its seed imposes no constraint on the next
root, which offers all seeds. Inherited clusters persist. A boundary
always follows a halving, so it never interrupts the count of first
splits at a fixed scale.

For each template we use the auxiliary tree of Section~\ref{secDet} down to
scale $u$ or an auxiliary singleton, keeping every nonempty auxiliary child
even if its actual part is empty. At the first node of scale $D$ on a path,
let $\mathcal A_0$ consist of the optimal clusters contained in its auxiliary
set. Its light members form the initial comparison family.
At pivot $i$ we remove the family $\mathcal R_i$ reached at the common
threshold of Lemma~\ref{lem55}. After the last pivot in the batch,
the remaining clusters lie in the final working set since each threshold
is at least $D/64$. We pass them to the residual child, if any, at the
same scale. At a halving we start afresh, using the reset auxiliary
set if a new segment begins. This fixes the tuples, thresholds and all
candidate sets for the analysis independently of the entering actual
set and the seeds.

We now apply the induction of Lemma~\ref{lemDtrace} within each tree.
All seeds are good at leaves. At internal nodes we test the preimages
of all allowed sets under symbol projection and the good seed sets of
all auxiliary children. A seed is good if each walk fraction differs
from the corresponding uniform measure by at most $N^{-7}$.
As before, the variance bound $N^{-18}$ and at most $15d+d+1\le17N$
tests give a failure fraction at most $17N^{-3}<1/2$. Thus every segment
has good root seeds independent of the incoming path.

By Lemma~\ref{lem55}, any choice of one allowed set per pivot has product
measure at least $N^{-9000}$, with each factor at least $N^{-5}$.
For a good seed, the relative loss per factor is at most $N^{-2}$, so
the resulting rectangle of walk indices has relative size at least
$(1-N^{-2})^dN^{-9000}\ge N^{-9001}$. A listed word hits it. Each child can separately take a good
endpoint since its good seeds have measure greater than $1/2$. These
walks need not be the ones used for the radii.

We start each segment with a good root seed and follow the stopping rule
of Section~\ref{sec51}. We extend only prefixes built this way. Before a
required subdivision, (i) and (ii) on the prefix imply by Lemma~\ref{lem52}
that at most $293$ inherited clusters are tiny. We realize the selection
for them as above and verify (i) and (ii) for the extended prefix.

At the start of the scale every pending light cluster is in the
comparison family because it lies in the actual set. Within a batch,
call a cluster untouched if no earlier pivot in that batch has reached it.
A pending light cluster untouched before pivot $i$ that lies in
$\mathcal R_i$ is reached since the chosen radius is at least $\rho_i$.
Thus every still untouched pending light cluster remains in the
comparison family, including across residual steps. A first light split
requires a cut at first contact. Lemma~\ref{lem55} rules out forbidden
splits and charges at most $(22/D)\sum_{C\in\mathcal R_i}q_C$ such
splits to pivot $i$. Any other first split pays for itself since
$22q_C/D\ge1$.

Along the path to the current subdivision, the families $\mathcal R_i$
removed at scale $D$ are pairwise disjoint and consist only of light clusters. Together with the distinct nonlight
clusters first split so far they form a subfamily $\mathcal L\subseteq
\mathcal A_0$. If $|\mathcal A_0|\ge2$, the cumulative number of
first splits is at most
\[
 \frac{22}{D}\sum_{C\in\mathcal L}q_C
 \le \frac{22}{D}\sum_{C\in\mathcal A_0}q_C < 22.
\]
Otherwise there is at most one. This proves (i) and (ii) after the
subdivision. Since no boundary interrupts the count or drops inherited
clusters, Lemma~\ref{lem52} applies to the entire prefix. Induction gives the trace.
\end{proof}

\begin{proof}[Proof of Theorem~\ref{thm13}]
If $n-m\le k$, use $n-m$ singletons. Otherwise minimize the root
table with $H=\emptyset$ over $a\le k$ and $t\le m$.
By Lemmas~\ref{lem52} and~\ref{lem56}, the trace meets both bounds
of Lemma~\ref{lem51}. Thus the unfolded tree has a feasible entry of
cost at most $\OPT_m^{\mathrm{diam}}$, and Section~\ref{sec53} preserves
this entry. Recover at most $k$ balls covering at least $n-m$ points.
Assign each covered point to one ball containing it and discard empty
clusters. The points assigned to a ball of radius $r$ have diameter
at most $2r$, giving total diameter at most $2\OPT_m^{\mathrm{diam}}$.
Lemma~\ref{lem54} gives deterministic polynomial time.
\end{proof}

\begingroup
\setlength{\parskip}{2pt plus 1pt minus 1pt}
\subsection{All Outlier Budgets in One Run}\label{sec55}

Both dynamic programs track the number of points reported as uncovered. We can therefore
choose the outlier budget after the algorithm has run.

\begin{corollary}\label{cor57}
Given $k$, each algorithm in Theorems~\ref{thm11} and~\ref{thm13} can return a list of at
most $n-k+1$ solutions in one deterministic run within its stated time bound.
For every outlier budget, the list contains a feasible solution meeting the
corresponding approximation guarantee.
\end{corollary}

\begin{proof}
The same $k$ singletons are optimal for all $m\ge n-k$. Recovering one solution for each
smaller budget gives at most $b=n-k+1$ solutions in total. For MSR, we merge components
before minimizing over guesses as in Section~\ref{sec32}. For MSD, we take entrywise minima
over root seeds. After minimizing over $a\le k$ for each $t$, we recover a solution for each
$m<n-k$ from the prefix minimum over $t\le m$. When enumerating MSR covers $\mathcal F$,
we use $t=\miss(\mathcal F)$.

For both algorithms, the auxiliary sets, lists and available seeds are independent
of $m$. Lemmas~\ref{lemDtrace} and~\ref{lem56} apply separately to each
optimum using the same tables. Different budgets may use different root
seeds. The extra output recovery preserves the running-time bounds.

The randomized MSR variant can also serve all budgets. Fix an optimum
for each $m<n-k$ before sampling and take $s=\lceil\log(nb/\delta)\rceil$
independent copies per component root. For each budget Lemma~\ref{lem37}
bounds the failure probability over all components at the correct guess
by $n2^{-s}\le\delta/b$. A union bound suffices even though the samples
are shared, and $b\le n$ preserves the running-time bound.
\end{proof}

The list size is tight for both problems, even on the line. Let $x_1=0$ and $x_j=8^{j-2}$
for $2\le j\le n$. For $1\le i\le n-k$, set $m=n-k-i$ and $\Delta_i=x_{i+1}-x_i$.
Since $x_i\le\Delta_i$, the first $i+1$ points fit in $B(x_i,\Delta_i)$. They also form a
cluster of diameter $x_{i+1}$. In either case, add $k-1$ singletons. Conversely, among
any $k+i$ covered points, at least $k+1$ lie in $\{x_i,\ldots,x_n\}$, so two share a
ball or a cluster. The rightmost of the two is at distance at least $\Delta_i$ from every
other input point. Any cluster containing both therefore has diameter at least $\Delta_i$,
and any ball centered in $V$ containing both has radius at least $\Delta_i$. Thus
$\OPT_m=\Delta_i$ and $\Delta_i\le\OPT_m^{\mathrm{diam}}\le x_{i+1}$. For either problem,
every $2$-approximation has cost in $[\Delta_i,2x_{i+1}]$. These intervals are disjoint
since $\Delta_{i+1}=7x_{i+1}$, and budget $n-k$ requires a zero-cost solution.
Hence $n-k+1$ distinct solutions are necessary.

\section{Conclusion}\label{sec6}

Our deterministic PTAS for MSR with outliers runs in
$n^{O(\min\{k,\log(1/\varepsilon)\})}$ time. Under the deterministic
$k$-Orthogonal Vectors Hypothesis, no deterministic approximation scheme
can achieve an exponent of $o(\min\{k,\log(1/\varepsilon)\})$ uniformly
in $k$ and $\varepsilon$. Under the randomized hypothesis, the same bound
holds for randomized schemes with success probability at least $7/8$.
Both bounds hold even without outliers and on metrics arbitrarily close to trees.

The number of shared balls controls the size of the dynamic program.
Fixing the pivots by local density lets us use short expander walks to
enumerate candidate partitions deterministically. As in the randomized
variant, we track $O(\log(1/\varepsilon))$ shared balls per subproblem
and respect both budgets.
Appendix~\ref{appE} gives the refined running time for both generators.

For MSD we keep shared balls at their original radii. A shift of the
partition grid lets us reuse tables and restart the deterministic
generator every $O(\log n)$ halvings. This yields a deterministic
polynomial-time $2$-approximation, optimal unless $\mathrm{NP}=\mathrm{RP}$.

\endgroup

\clearpage
\appendix

\section{A Tight Example for the Number of Shared Balls}\label{appA}

The logarithmic term in Lemma~\ref{lem34} comes from large shared balls of
different radii. We construct an instance in which all these balls contain a
common point \(o\). A nearby point \(v\) lies outside the enlargement of each
of these balls. Keeping \(o\) and \(v\) together as the scale decreases forces
the region containing them to inherit all the balls while still requiring
further subdivision.

\begin{lemma}\label{lemA1}
For every integer \(t\ge 1\), there is a tree metric with \(k=t+6\), \(m=0\),
and \(\varepsilon=2^{-t-4}\) for which the sampling variant has an admissible trace of
\(\mathcal F^\star\) that reaches a two-point region that requires further
subdivision and inherits \(t=\log(1/\varepsilon)-4\) large shared balls.
\end{lemma}

\begin{proof}
Join a root \(o\) to a leaf \(v\) by an edge of length \(1/32\). For each
\(i\in\{1,\ldots,t\}\), let \(r_i=2^{i-1}\). Join \(o\) to a vertex \(c_i\)
by an edge of length \(r_i\) and attach \(k+1\) leaves to \(c_i\) by edges
of the same length. We call \(c_i\) and its leaves arm \(i\). Take the
shortest-path metric on all vertices of the tree, as illustrated in
Figure~\ref{fig1}. Since \(n=2+t(k+2)>k\) and
\(k=t+6>\log(1/\varepsilon)=t+4\), the sampling variant of Section~\ref{sec35}
uses the dynamic program.

\begin{figure}[htbp]
  \centering
  \includegraphics[width=.94\linewidth]{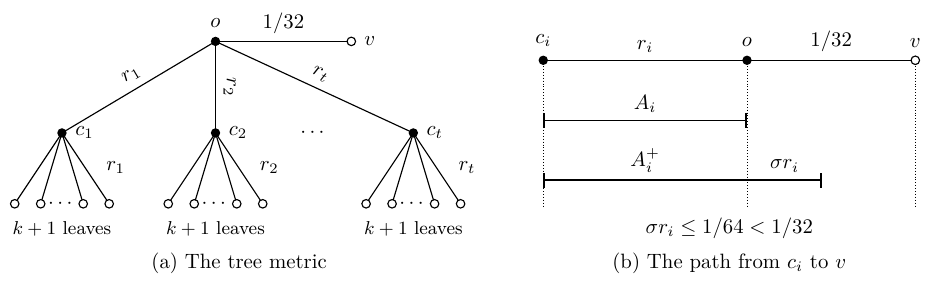}
  \caption{The tree metric and the effect of enlarging \(A_i=B(c_i,r_i)\).
  The edges from \(c_i\) to \(o\) and to its \(k+1\) leaves all have length
  \(r_i=2^{i-1}\). The bars show the two radii along the path from \(c_i\)
  to \(v\). The original ball reaches \(o\), but the enlarged ball still
  misses \(v\). Lengths are schematic.}\label{fig1}
\end{figure}

\paragraph{The optimal cover.}
Each ball \(A_i=B(c_i,r_i)\) covers arm \(i\) and the root \(o\). Together
with \(B(v,0)\), these balls cover \(V\) at total cost
\(\sum_{i=1}^t r_i=2^t-1\).

Fix a cover by at most \(k\) balls of total cost at most \(2^t-1\). As in
Lemma~\ref{lem41}, consider the arms in decreasing order of \(i\). For each \(j>i\),
suppose we have identified a ball centered at \(c_j\) of radius at least \(r_j\).
After subtracting these required radii, the sum of the excess radii of the identified
balls and the full radii of the remaining balls is at most
\(\sum_{j=1}^i r_j=2r_i-1\).

Choose a leaf of arm \(i\) that is not a center, which is possible since this arm has
\(k+1\) leaves. Its distance from \(c_j\) for \(j>i\) is \(r_j+2r_i\), so none of the
previously identified balls can reach it with the remaining budget of \(2r_i-1\).
Every other possible center except \(c_i\) is at distance at least \(2r_i\) from
the leaf. Hence, a ball centered at \(c_i\) with radius at least \(r_i\) must cover it.

The required radii already sum to \(2^t-1\), so these balls are exactly
\(A_1,\ldots,A_t\) and all remaining balls have radius zero. None of the \(A_i\)
covers \(v\). Thus the minimum-cost cover with the fewest balls, as chosen in
Section~\ref{sec2}, is \(\mathcal F^\star=\{A_1,\ldots,A_t,B(v,0)\}\).

\paragraph{The stopping rule.}
We next show that the trace must continue as long as \(o\) and \(v\) remain in the
same region. Consider the correct guess \(r=r_{\max}=r_t\) and recall that
\(\sigma=\varepsilon/2\). All vertices belong to one initial component
since every tree edge has length at most \(r_t\). For each
\(i\), we have \(d(c_i,v)=r_i+1/32\), whereas
\[
    \sigma r_i\le \sigma r_t=\tfrac{1}{64}<\tfrac{1}{32}=d(o,v).
\]
Thus, no enlarged ball \(A_i^+\) covers \(v\), and \(B(v,0)\) remains pending.

Any region \((S,z,D)\) containing both points has \(D\ge d(o,v)/2=1/64>u\),
where \(u=r_t/\lceil k/\sigma\rceil=1/(64k)\). If \(B(v,0)\) is the only
pending ball, the total pending radius is zero. Otherwise, at least two balls
are pending, and \(B(z,D)\) covers all of them. Lemma~\ref{lem21} then gives
\(\sum_{A\in\mathcal A_S}r_A<D\). Hence, none of the stopping conditions in
Section~\ref{sec32} applies while \(o\) and \(v\) remain together.

\paragraph{An admissible path.}
It remains to find admissible radii that keep \(o\) and \(v\) together until the scale drops below \(1/2\).
At that point, the region has diameter less than one, whereas every other vertex
is at distance at least one from \(o\). Consider a pivot \(x\) at scale \(D\ge 1/2\) while both points remain
unassigned. A radius separates the pair precisely when it is at least the
smaller of \(d(x,o)\) and \(d(x,v)\) and strictly below the larger. Since
these distances differ by at most \(1/32\) and the grid spacing is \(D/J\),
at most
\[
    \frac{J}{32D}+1\le\frac{J}{16}+1<\frac{J}{8}
\]
grid radii separate the pair. Lemma~\ref{lem35} gives at least \(5J/32\) admissible
indices, so we can choose one that keeps the two points together.

If the pivot takes neither point and \(B\le8\), both enter the residual region.
For \(B>8\), we repeat the argument at each subsequent pivot until one takes
both points or they enter the residual region. Once a pivot takes both points,
we finish any remaining scans with admissible radii. Preliminary halvings
preserve the point set. Each step along the path either halves the scale or
passes to a residual region with strictly fewer points. We therefore reach
a region of scale \(D<1/2\) containing both \(o\) and \(v\).

Thus the region is exactly \(\{o,v\}\). Each \(A_i\)
contains \(o\) but also contains \(c_i\) outside this region. It must
therefore have been split earlier, and the sharing rule has passed it to
every subsequent region containing \(o\). All \(t\) inherited balls are
large since \(r_i\ge 1>D\), and the stopping rule still requires a
subdivision.

Every prescribed grid index has positive probability under Algorithm~\ref{alg1},
so the finite sequence of choices along this path occurs with positive probability.
Conditional on these choices, the remaining subproblems, including the two-point
region, use independent fresh randomness. By Lemma~\ref{lem37}, each has an
admissible continuation with probability at least \(1/2\), so the path extends
to a complete admissible trace with positive probability.
\end{proof}

Thus, under the sharing rule of Section~\ref{sec31}, the logarithmic upper bound in
Lemma~\ref{lem34} is tight up to an additive constant in the worst case over
admissible traces.

\section{Euclidean Inputs Given by Rational Coordinates}\label{appB}

Euclidean distances between points with rational coordinates can be irrational.
We round all distances up to multiples of a common step size, obtaining a
rational metric. Every cover feasible in this metric remains feasible under the
original distances, and the step size limits the increase in the optimal cost.

\begin{proposition}\label{propB1}
Theorem~\ref{thm11} holds for MSR with outliers on \(n\) distinct points
given by rational coordinates in arbitrary dimension, provided that the
centers are restricted to the input points. The input length includes the
binary encodings of the coordinates and all numerical parameters.
\end{proposition}

\begin{proof}
Let \(V\subseteq\mathbb Q^p\) be the input point set, and let \(d\) denote
the Euclidean distance. Let \(Q\) be the product of the positive
denominators of all input coordinates. Since \(Qx\) is an integer vector
for every \(x\in V\), any two distinct points in \(V\) are at distance at
least \(1/Q\).

Set \(b=\varepsilon/(4Q)\) and define
\[
    \widetilde d(x,y)=b\left\lceil\frac{d(x,y)}{b}\right\rceil
    \qquad\text{for all }x,y\in V.
\]
Since the ceiling function is subadditive, the triangle inequality for
\(d\) implies the triangle inequality for \(\widetilde d\). Rounding
preserves zero distances and increases every positive distance by less than
\(b\). As \(b\le \varepsilon d(x,y)/4\) for distinct \(x,y\), we obtain
\[
    d(x,y)\le \widetilde d(x,y)\le (1+\varepsilon/4)d(x,y).
\]

Let \(\OPT_m\) and \(\widetilde{\OPT}_m\) denote the optimal costs under
\(d\) and \(\widetilde d\), respectively. Increasing each radius of an
optimal cover under \(d\) by a factor of \(1+\varepsilon/4\) preserves its
coverage under \(\widetilde d\). Conversely, every ball under \(\widetilde d\)
covers at least the same points under \(d\) without any increase in radius.
Hence,
\[
    \OPT_m\le\widetilde{\OPT}_m\le(1+\varepsilon/4)\OPT_m.
\]
We apply Theorem~\ref{thm11} to \((V,\widetilde d)\) with accuracy parameter
\(\varepsilon/2\) and return the same centers and radii. The resulting solution
uses at most \(k\) balls and leaves at most \(m\) points uncovered. Its cost is at most
\[
    (1+\varepsilon/2)\widetilde{\OPT}_m
       \le (1+\varepsilon/2)(1+\varepsilon/4)\OPT_m
       \le (1+\varepsilon)\OPT_m,
\]
where the last inequality follows from \(0<\varepsilon\le 1/2\).

It remains to construct the rounded metric in polynomial time without evaluating
square roots. For each pair \(x,y\in V\), the index \(j=\lceil d(x,y)/b\rceil\)
is the smallest nonnegative integer satisfying
\[
    j^2b^2\ge \lVert x-y\rVert_2^2.
\]
Both sides are rational, and the denominator of the squared distance divides
\(Q^2\). We find \(j\) by doubling and binary search. Since \(Q\) and \(j\)
have bit lengths linear in the input length, we can compute the entire rounded
distance matrix in polynomial time.

The rounded instance has encoding length polynomial in the original input length.
Since \(\log(1/\varepsilon)\ge 1\), halving \(\varepsilon\) increases
\(\log(1/\varepsilon)\) by at most a factor of two. The overall running time
therefore remains \(n^{O(\min\{k,\log(1/\varepsilon)\})}\).
\end{proof}

\section{Hardness of Approximating MSD}\label{appC}

To establish the optimality of the factor \(2\) in Theorem~\ref{thm13}, we use
the reduction from \textsc{Clique} given by Doddi et~al.~\cite[Proposition~2]{DMR00}. The key observation
is that any feasible clustering of cost below \(2\) in the resulting MSD
instance certifies the existence of a clique of the required size in the
original graph.

\begin{proposition}\label{propC1}
For any constant \(0<\eta\le 1\), a randomized polynomial-time
\((2-\eta)\)-approximation algorithm for MSD with outliers that succeeds with
probability at least \(2/3\) implies \(\mathrm{NP}=\mathrm{RP}\). This holds
even when \(m=0\) and all distances between distinct points belong to
\(\{1,2\}\).
\end{proposition}

\begin{proof}
Let \(G=(V,E)\) be an instance of \textsc{Clique} with \(n\) vertices and
target clique size \(2\le r\le n\). We construct an MSD instance on \(V\) by
setting \(d(u,u)=0\) for every \(u\in V\) and, for distinct vertices
\(u,v\in V\), defining
\[
    d(u,v)=
    \begin{cases}
      1, & \text{if }\{u,v\}\in E,\\
      2, & \text{otherwise.}
    \end{cases}
\]
The triangle inequality holds since every nonzero distance lies between \(1\)
and \(2\). We set \(k=n-r+1\) and \(m=0\). The resulting metric and both
parameters can be constructed in polynomial time.

Since \(m=0\) and \(k<n\), every feasible clustering contains a nonsingleton
cluster and hence has cost at least \(1\). Placing all vertices in a single
cluster gives a solution of cost at most \(2\). As all cluster diameters are
integral, the optimum is either \(1\) or \(2\).

If \(G\) contains an \(r\)-clique, we place its vertices in one cluster and
each remaining vertex in a singleton cluster. This gives exactly \(k\)
clusters of total diameter \(1\).

Conversely, any feasible clustering of cost \(1\) has exactly one nonsingleton
cluster \(C\). Since its diameter is \(1\), the vertices of \(C\) form a clique.
Each remaining vertex forms a singleton cluster. As there are at most \(k\)
clusters in total, we have
\[
    |C|\ge n-(k-1)=r.
\]
We conclude that
\[
    \OPT_0^{\mathrm{diam}}=
    \begin{cases}
      1, & \text{if } G \text{ contains an } r\text{-clique},\\
      2, & \text{otherwise.}
    \end{cases}
\]

This gap yields an RP algorithm for \textsc{Clique}. We run the assumed
\((2-\eta)\)-approximation algorithm on the constructed MSD instance and accept
if and only if it returns a feasible clustering of cost below \(2\).
Checking feasibility and computing the total diameter of the returned clusters
both take polynomial time.

If \(G\) contains an \(r\)-clique, the algorithm returns a feasible clustering
of cost at most \(2-\eta<2\) with probability at least \(2/3\). If \(G\)
contains no \(r\)-clique, every feasible clustering has cost at least \(2\),
so we always reject.
Thus, \(\text{\textsc{Clique}}\in\mathrm{RP}\). Since \textsc{Clique} is NP-complete
and \(\mathrm{RP}\subseteq\mathrm{NP}\), we obtain \(\mathrm{NP}=\mathrm{RP}\).
\end{proof}

\section{The Exact Exponent for Fixed Parameters}\label{appD}

Here we bound the total running time, including the time to read the distance matrix.
The exponent is the infimum of the numbers $c$ for which time $O(n^{c+\xi})$
is achievable for every fixed $\xi>0$.

\begin{theorem}\label{thmD1}
Fix $k\ge4$ and rational $0<\varepsilon\le1/2$. For every fixed $\xi>0$, there is a
deterministic algorithm that computes $(1+\varepsilon)$-approximate MSR covers for all
outlier budgets simultaneously in total time $O_{k,\varepsilon,\xi}(n^{k+\xi})$
on rational metrics with $O(\log n)$ bits per entry.
For a constant number of distinct distances it can compute exact optima.

For fixed $m\ge0$ and $\varepsilon<1/(2^k-1)$, the optimal exponent is
exactly $k$ for deterministic algorithms under the deterministic $k$-OV
hypothesis. Under the randomized $k$-OV hypothesis, the same holds for
randomized algorithms with success probability at least~$7/8$.
\end{theorem}

\begin{proof}
We may shrink each ball until a covered point lies on its boundary.
Keep radius zero and round each positive radius $r$ up to the least
$d_{\min}(1+\varepsilon)^j\ge r$, where $d_{\min}$ is the
smallest positive distance and $j\ge0$ is an integer. The ratio of the largest
to the smallest positive distance is polynomial in $n$, so there are
$O_\varepsilon(\log n)$ choices of $O_\varepsilon(\log n)$ bits each.
Rounding preserves coverage and increases cost by a factor of at most
$1+\varepsilon$. For a constant number of distinct distances, \mbox{skip rounding.}

Enumerate ordered $k$-tuples of radii, padding shorter covers with zero-radius
balls. We charge each tuple the sum of its radii and discard duplicate balls on output.
For fixed radii, scanning all $n$ points for each of the $n^k$ center
tuples takes $O(n^{k+1})$ distance comparisons. We avoid this extra factor
of $n$ by enumerating only the first $k-4$ centers. For each such prefix,
a single matrix product counts the uncovered points for all $n^4$ choices
of the remaining four centers.

Index the next two centers by $u\in V^2$ and the last two by $w\in V^2$.
For $v\in V$, let $P_{u,v}$ indicate that all first $k-2$ balls miss $v$,
and let $Q_{v,w}$ indicate that both remaining balls miss $v$.
The $n^2\times n$ by $n\times n^2$ product over the integers satisfies
\[
 (PQ)_{u,w}=\sum_{v\in V}P_{u,v}Q_{v,w}
 =\#\{\text{points missed by all }k\text{ balls}\}.
\]
Let $t$ be the minimum entry of $PQ$. Since the radii fix the cost before deduplication, a minimizing
pair $(u,w)$ serves all budgets $m\ge t$, and no smaller budget is feasible
for this prefix and these radii. We keep the cheapest cover for each $t$ and
take prefix minima over $t$ to obtain solutions for all budgets.

Uzna\'nski~\cite[Corollary~1.2]{Uzn26} proves $\omega(1,1/2,1)=2$ over the rationals.
With $N=n^2$, our $N\times N^{1/2}$ by $N^{1/2}\times N$ product thus has
arithmetic exponent four in $n$.

The same exponent holds for the total running time. For $\theta=\xi/2$, the asymptotic
rank bound applied to tensor powers gives a fixed integer $b\ge2$ and a rational
bilinear formula of rank at most $b^{4+\theta}$ for multiplying $b^2\times b$ by
$b\times b^2$ matrices. We round $n$ up to the next power of $b$ by zero-padding both
matrices, recurse on blocks, and scan only entries indexed by $u,w\in V^2$.
Clearing denominators in the three linear maps introduces a fixed integer factor
per level, removed at the end. Each map increases magnitudes by at most a constant
factor, and only leaf products multiply data values. Thus after $O_b(\log n)$
levels, intermediate integers have $O_b(\log n)$ bits. The linear maps cost
$O_b(s^4)$ operations at inner dimension $s$, giving
$O_\theta(n^{4+\theta}\log^{O(1)}n)$ time per product, including
construction and scanning. There are $n^{k-4}$ prefixes per radius tuple and
$O_{k,\varepsilon}((\log n)^k)$ tuples. For fixed $k$, the remaining
polylogarithmic factors are absorbed by $n^{\xi/2}$, giving the stated bound.

For the lower bound, fix $m$ and set $\ell=k$ and $R=1$ in Section~\ref{sec43}.
Condition~\eqref{eqgap} becomes $\varepsilon<1/(2^k-1)$. All distances are integers
at most $2^{k+1}$, so each distance fits in $O(\log n)$ bits. For each algorithm
class, Section~\ref{sec43} rules out a total running time of $O(n^{k-\eta})$
for every fixed $\eta>0$ under the corresponding hypothesis. The optimal
exponent for exact MSR on integer metrics of diameter at most $2^{k+1}$
is therefore also $k$ in each case.
\end{proof}

Fix $\gamma>0$ and set $R=\lceil1/\gamma\rceil$. For distances encoded in $O(\log n)$ bits each,
under the respective hypotheses of Theorem~\ref{thmD1}, the optimal exponent
for $(1+\varepsilon)$-approximation remains $k$ for both algorithm classes
whenever $\varepsilon<1/(R(2^k-1))$, even when the algorithm is given the
tree from Corollary~\ref{cor44}. The upper bound uses only $d$.
For the lower bound, take $\ell=k$ in Section~\ref{sec43}. Then~\eqref{eqgap}
holds, and Lemma~\ref{lem43} supplies the tree.

\clearpage
\section{A Refined Running Time Bound for MSR}\label{appE}

To reduce the number of possible inherited sets, we round each ball's
radius once, when it first becomes shared. At most $21$ new balls per
subdivision need to be shared on the traces of Section~\ref{sec3},
so we can still enumerate the new balls exactly.

\begin{theorem}\label{thmE1}
There is a randomized algorithm for MSR with outliers in general metrics that, given
$0<\varepsilon\le1/2$ and $0<\delta<1/2$, always returns a feasible solution and
achieves a $(1+\varepsilon)$-approximation with probability at least $1-\delta$.
Under the running-time convention of Section~\ref{sec2}, the running time is
\[
  \left(\frac n\varepsilon\right)^{\min\{k,\log(1/\varepsilon)\}+O(1)}.
\]
\end{theorem}

\begin{proof}
If $n-m\le k$, we return a zero-cost solution. Otherwise, we use the recursive
partitions and dynamic program of Section~\ref{sec3} for all $k$, with accuracy
parameter $\eta=\varepsilon/4$ and failure probability $\delta$. We retain the
sampling procedure and modify how the dynamic program represents and passes shared balls.

\paragraph{Rounding shared balls.}
Fix a guess $r$ for $r_{\max}$. For each $A\in\mathcal B$ with $0<r_A\le r$, let
\[
  x_A=(1+\eta/2)r_A,\qquad y_A=x_A+\frac rk.
\]
Here $x_A$ is the radius paid for when $A$ first becomes shared in Section~\ref{sec3}.

For each center separately, order the candidates by nondecreasing $y_A$. Starting
with the smallest remaining value $y$, group together all remaining balls with
$y_A\le(1+\eta)y$. Repeat until all balls have been grouped. For each ball $A$,
let $\widehat x_A$ be the largest value of $x_B$ in its group and define its
representative by $\widehat A=B(c_A,\widehat x_A)$. By construction,
$\widehat x_A+r/k\le(1+\eta)(x_A+r/k)$, so
\begin{equation}\label{eqEround}
  x_A\le\widehat x_A\le(1+\eta)x_A+\frac{\eta r}{k}.
\end{equation}
The smallest values of consecutive groups increase by a factor greater than
$1+\eta$. Since $r/k\le y_A\le 2r+r/k$, each center has
$O(\eta^{-1}\log(2k))$ representatives.

\paragraph{States and inheritance.}
Let $K=21$, $W=294+\lceil\log(8/\eta)\rceil$, and $w=\min\{k,W\}$.
Each table $T_{S,H}$ is now indexed by a set $H$ of at most $w$ inherited
representatives. These balls have already been paid for. At termination, opening
no additional ball reports $t_H=|S\setminus\bigcup_{B\in H}B|$ points as uncovered.
The other terminal choice remains unchanged.

For each partition $\mathcal P$ of $S$, enumerate sets $\mathcal C$ of at most $K$
candidate balls of radius at most $r$ that lie entirely in $S$ and are split by
$\mathcal P$. We test these conditions on the original balls. Write
$\widehat{\mathcal C}=\{\widehat A:A\in\mathcal C\}$ and require
\[
  |H\cup\widehat{\mathcal C}|=|H|+|\mathcal C|\le w.
\]
We open the representatives in $\widehat{\mathcal C}$, charging their radii and
$|\mathcal C|$ openings once at $S$.

A representative may meet more children than its original ball.
As in Section~\ref{sec51}, allow each child $U$ any subset
$H_U\subseteq H\cup\widehat{\mathcal C}$. Minimize its table entrywise
over copies and allowed subsets before merging by~\eqref{eq2}.
Keep the parent constraint $|H|+|\mathcal C|+\sum_U a_U\le k$.
Every ball in $H_U$ was paid for here or at an ancestor, so the proof
of Lemma~\ref{lem31} applies with representatives in place of expansions.
Combine components as in Section~\ref{sec32}, retaining the single ball
covering $V$ as a feasible alternative.

\paragraph{Approximation guarantee.}
Fix the correct guess $r=r_{\max}$. By Section~\ref{sec34}, with probability at
least $1-\delta$, every component admits an admissible trace of $\mathcal F^\star$.
Fix such traces. By Lemmas~\ref{lem32}--\ref{lem34}, they use at most $k$ openings,
report at most $m$ uncovered points, and have total cost at most $(1+\eta)\OPT_m$.

Replace each shared expansion $A^+$ by $\widehat A$ at its first opening.
Pass it to precisely the children inheriting $A$ in the original trace.
No singleton ball is split. The optimal balls have distinct centers, since
otherwise we could remove one of two concentric balls. Thus their representatives
are distinct. All opening counts and inherited set sizes stay unchanged.
Keep the original terminal decisions. Since $A^+\subseteq\widehat A$,
a terminal region reporting $t$ points now reports $t'\le t$. Merging these
new counts up the tree preserves the outlier bound. The additive term
in~\eqref{eqEround} is paid at most $k$ times, giving total cost at most
\[
  (1+\eta)^2\OPT_m+\eta r
  \le \big((1+\eta)^2+\eta\big)\OPT_m
  \le (1+\varepsilon)\OPT_m,
\]
where we used $r\le\OPT_m$ and $\eta=\varepsilon/4$.

\paragraph{Running time.}
Put $Q=n/\varepsilon$ and $h=\min\{k,\log(1/\varepsilon)\}$. Each guess $r$ yields
$N=O(Q\log(2k))$ representatives. Since $W=299+\lceil\log(1/\varepsilon)\rceil$,
we have $w\le h+300$. Also $e^{N/Q}=(2k)^{O(1)}\le Q^{O(1)}$. Hence
\[
  \sum_{j=0}^{w}\binom Nj
  \le Q^w\sum_{j\ge0}\frac{(N/Q)^j}{j!}
  = Q^w e^{N/Q}
  \le Q^{h+O(1)}.
\]
For each inherited set and partition, enumerating new balls takes
$n^{O(1)}$ time since $K=21$. Each child considers at most $2^w=O(1/\varepsilon)$
subsets per copy, independently of the other children. Index tables by
sorted lists of centers and representative radii. Lemma~\ref{lem38} and
Section~\ref{sec35} bound the remaining factor by $Q^{O(1)}$, including
$O(\log(n/\eta))$ preliminary halvings per copy. The same analysis applies to
exact arithmetic since each representative radius is an expanded candidate radius.
\end{proof}

\begin{corollary}\label{corE2}
For $0<\varepsilon\le1/2$, there is a deterministic $(1+\varepsilon)$-approximation
for MSR with outliers in general metrics. It uses at most $k$ balls, leaves at
most $m$ points uncovered and runs in time
$(n/\varepsilon)^{\min\{k,\log(1/\varepsilon)\}+O(1)}$
under the convention of Section~\ref{sec2}.
\end{corollary}
\begin{proof}
Handle zero cost as above. Put $\eta=\varepsilon/4$ and $Q=n/\varepsilon$.
For every $k$, generate the partitions and copies of Section~\ref{secDet}
at accuracy $\eta$ and compute only the representative tables.

For the analysis, fix the unrounded traces of Lemma~\ref{lemDtrace} for
$r=r_{\max}$. They meet both bounds with $K,W$ as in the proof of Theorem~\ref{thmE1}. By the proof of
Lemma~\ref{lem32} their combined cost is at most $(1+\eta)\OPT_m$.
The lists are independent of the inherited sets, so we may keep all
partitions, copies and terminal decisions and pass representatives along
the original inheritance relations. The preceding rounding argument
preserves both budgets and gives the claimed cost. The bound on the number of tables
per copy is unchanged, and Lemma~\ref{lemDsize} contributes only a $Q^{O(1)}$ factor.
\end{proof}

\paragraph{Lower bound.}

Fix $k,m,\varepsilon$ with $\ell=\lfloor\min\{k,\log(1/\varepsilon)\}\rfloor\ge3$.
Since $\varepsilon(2^\ell-1)<1$, condition~\eqref{eqgap} holds for $R=1$.
For any fixed $\xi>0$, Section~\ref{sec43} rules out a deterministic
$(1+\varepsilon)$-approximation in total time $O(n^{\ell-\xi})$ under the
deterministic $k$-OV hypothesis. Under the randomized hypothesis, this
extends to randomized algorithms with success probability at least~$7/8$.
Set $\delta=1/8$ in Theorem~\ref{thmE1}. With $O(\log n)$ bits per distance,
the omitted polynomial factor adds only an absolute constant to the exponent.
Hence the exponents in Corollary~\ref{corE2} and Theorem~\ref{thmE1} are
optimal up to an additive constant under the deterministic and randomized
hypotheses, respectively.

\clearpage
\pdfbookmark[2]{Implementation refinements for MSR and MSD}{implementation}
\subsection*{Implementation refinements for MSR and MSD}\label{secImpl}

\paragraph{One merge per available set.}
Fix a partition and its associated child copies. The available representative
set $P$ determines all child options. We can therefore merge once per $P$ and then charge
the parent for the new representatives.

Let $L$ be the set of representatives of original candidates of radius
at most $r$ that lie in $S$ and are split by the partition. Given $H$,
we can use exactly those $P\supseteq H$ with $|P|\le w$,
$P\setminus H\subseteq L$ and $|P\setminus H|\le K$. Indeed, we can choose
an eligible original ball for each new representative, and these balls
are necessarily distinct.

For each child $U$, visit all $P$ with $|P|\le w$ in increasing order of size and compute
\[
 G_U(P)=\min\left\{\min_{\rm copies}T_{U,P},\
                    \min_{x\in P}G_U(P\setminus\{x\})\right\}.
\]
The entrywise minimum covers every inherited subset, since each proper
subset omits some $x$. Merge the $G_U(P)$ by~\eqref{eq2} once per $P$
to obtain $M(P)$, discarding entries with $a+|P|>k$.

Let $F_j(H)$ allow at most $j$ new representatives at the parent.
Visit the sets $H$ in decreasing order of size. Set $F_0(H)=M(H)$ and
for $1\le j\le K$ compute
\[
 F_j(H)[a,t]=\min\left\{M(H)[a,t],\
  \min_{x\in L\setminus H}\bigl(r_x+F_{j-1}(H\cup\{x\})[a-1,t]\bigr)\right\}.
\]
Here $r_x$ is the radius of $x$. Invalid entries, including those for
sets larger than $w$, have value $+\infty$. Each path from $H$ to $P$
charges each added ball once and leaves $t$ unchanged. Conversely, the
balls in $P\setminus H$ can be added in any order. Thus $F_K(H)$ gives
exactly the original transition. Minimize over partitions and terminal
choices as before, storing minimizing choices for recovery.

Enumerate adjacent pairs by deleting one member of the larger set.
This gives at most $w$ pairs per set in each pass, with at most $K$
updates per pair in the second pass for each entry. For MSD use the
same recurrences in Section~\ref{sec51} with the original balls,
$L=\mathcal B$ and $w=\min\{k,W_{\mathrm{diam}}\}$.

\paragraph{Removing duplicates.}
Algorithm~\ref{alg2} needs walk multiplicities when selecting radii.
For child seeds, keep one copy per distinct endpoint, at most
$\min\{M',|\Omega|\}$ per child. Within a parent copy, keep just one
partition for each assignment of points to pivot or residual labels.
The labels fix the auxiliary children, and the seed lists agree.
For MSD do this on the full template before restricting it to an entrance.

\paragraph{Fewer root seeds.}
At each nonterminal component or segment root let $N=2^h$ be its local
parameter from Section~\ref{secDet}. Fix an optimum and, for MSR, take
$r=r_{\max}$. The proofs of Lemmas~\ref{lemDtrace} and~\ref{lem56} bound the
number of bad seeds by $17|\Omega|/N^3$. Hence any fixed set of
$\lfloor17|\Omega|/N^3\rfloor+1$ distinct seeds includes a good seed.
The same set works for all outlier budgets, though the good seed may
vary. Keep all distinct endpoints for children within the component or segment.

\paragraph{Small $k$.}
For $k\le21$ the deterministic generator can omit seeds and use the
first grid radius at every pivot, retaining the grid shifts and segment
boundaries for MSD. On the resulting trace, inherited and newly split
balls or clusters form disjoint subfamilies of the optimum. Their combined
size is at most $k\le K$, so both size bounds in Lemma~\ref{lem32}
or~\ref{lem51} hold at every subdivision.
The auxiliary tree and the scales at its nodes are unchanged, so the same
bounds on the number of copies apply.

\clearpage
\section{Two Estimates for the Proof of Lemma~\ref{lemLists}}\label{appF}

\subsection{Separated Groups with a Common Threshold}\label{secCharge}

Fix a pivot $x$ and a family $\mathcal D$ of light balls of $\mathcal F^\star$.
For a grid radius $R$, let $s(R)$ be the sum of the radii of balls in
$\mathcal D$ reached by $R$, divided by $D$. Let $\tau(R)$ count the balls cut
and put $b(R)=\lfloor22s(R)\rfloor$. As in Lemma~\ref{lem35}, all reached
balls lie in $B(x,13D/22)$, so $b(R)\le13$.

For $0\le j\le13$ let $G_j$ consist of the grid radii in $[D/16,D/2)$
satisfying $\tau(R)\le j\le b(R)$. For every grid radius in this interval,
\[
 1\le\frac{\tau(R)}{b(R)+1}
       +\sum_{j=0}^{13}\frac{\mathbf 1_{\{R\in G_j\}}}{j+1}.
\]
Indeed, when $\tau(R)\le b(R)$ the sum contains $b(R)-\tau(R)+1$ terms
of size at least $1/(b(R)+1)$. Otherwise the first term suffices.
Summing the first term and dividing by $J$ gives at most $2H_{13}/22+n/J$
by~\eqref{eqcharge}. In the ordering used there, whenever ball $i$ is cut,
$s(R)\ge s_i$, so its contribution is at most
$(2a_i+1/J)/(\lfloor22s_i\rfloor+1)$. Since the interval contains $7J/16$
indices and $n/J\le1/256$, some $j$ satisfies
\[
 \frac{|G_j|}{J}\ge
 \frac{7/16-2H_{13}/22-1/256}{H_{14}} > \frac{17}{400}.
\]
Set $\rho=\min G_j$. Each radius in $G_j$ cuts at most $j\le22s(\rho)$ balls.
Take the first $J/2048$ remaining radii in $G_j$, skip the next $10J/4096$
grid indices and repeat. Since $(15\cdot2+14\cdot10)/4096<17/400$, we obtain
$15$ groups separated by more than $10D/4096$, all with the same threshold.

\subsection{Expected Number of Cuts over a Batch}\label{secLoss}

Use the starts and symbols of Lemma~\ref{lemLists}. Fix $A\in\mathcal D_1$ and write
\[
 a_i=\frac{J}{L}\Big(\min_{y\in A}d(x_i,y)/D-1/64\Big)_+,\quad
 p_i=\Pr[B_i\ge a_i],\quad s_i=\sum_{j<i}p_j,\quad
 X_i=\sum_{j<i}\mathbf1_{\{B_j\ge a_j\}} .
\]
The first radius in window $B_i$ reaches $A$ exactly when $B_i\ge a_i$.
Thus $A\in\mathcal S_i$ exactly when $X_i=0$. Given $B_i$, the earlier indicators
are four-wise independent with unchanged means. Only fourth powers and pairs of
squares contribute to the fourth centered moment, so
$\mathbb E[(X_i-s_i)^4\mid B_i]\le s_i+3s_i^2$.
For $s_i\ge2$ divide by $s_i^4$ to obtain
$\Pr[X_i=0\mid B_i]\le4/s_i^2$. Thus the conditional probability is at most
$f(s_i)$, where $f(0)=1$ and $f(s)=\min\{1,4/s^2\}$ for $s>0$.

Let $g_i(B_i)$ be the probability that a fresh uniform symbol has $T<h$
and cuts $A$ at $i$. Averaging over the starts gives
$\Pr[B_i+T=\ell,\ T<h]\le\tfrac34\sum_{b=0}^{\ell}2^{-b}4^{b-\ell}
\le\tfrac32\,2^{-\ell}$.
A cut requires $\ell\ge\lfloor a_i\rfloor$. At most $Lw_A$ grid indices cut
$A$, and the index within a window is uniform. Hence
$\mathbb E[g_i(B_i)]\le\tfrac32 w_A2^{-\lfloor a_i\rfloor}
\le3w_A(p_i+2^{-h})$, since $p_i=2^{-\lceil a_i\rceil}$ if
$\lceil a_i\rceil<h$ and $p_i=0$ otherwise.

Conditioning on $B_i$ now bounds the contribution of $A$ to $\mathbb E\sum_i z_i$ by
\[
 \sum_i\mathbb E[\mathbf1_{\{X_i=0\}}g_i(B_i)]
 \le 3w_A\sum_i f(s_i)(p_i+2^{-h})\le18w_A .
\]
Indeed, $d2^{-h}\le1$ and $\sum_i p_i f(s_i)\le1+\int_0^\infty f(t)\,dt=5$.
The left sum exceeds the integral over the same intervals by at most the
mesh size times the total drop, at most one. Summing over $A$ proves the estimate.

\clearpage
\pdfbookmark[1]{References}{references}
\end{document}